\documentclass[11pt,a4paper]{article}
\usepackage[utf8]{inputenc}
\usepackage[T1]{fontenc}
\usepackage{amsmath,amssymb,amsthm}
\let\amsBox\Box            
\usepackage{latexsym}       
\let\Box\amsBox
\usepackage{enumerate}
\usepackage{xcolor}
\usepackage{lmodern}
\usepackage{graphicx}
\usepackage{hyperref}
\usepackage[margin=2.5cm]{geometry}
\theoremstyle{plain}
\newtheorem{theorem}{Theorem}[section]
\newtheorem{lemma}[theorem]{Lemma}
\newtheorem{proposition}[theorem]{Proposition}
\newtheorem{corollary}[theorem]{Corollary}

\theoremstyle{definition}
\newtheorem{definition}[theorem]{Definition}

\theoremstyle{remark}
\newtheorem{remark}[theorem]{Remark}
\newcommand{\Prop}{\mathsf{Prop}}
\newcommand{\Koz}{\mathsf{Koz}}
\newcommand{\Sub}{\mathsf{Sub}}
\newcommand{\Free}{\mathsf{Free}}
\newcommand{\Bound}{\mathsf{Bound}}
\newcommand{\Nom}{\mathsf{Nom}}
\newcommand{\Kozh}{\mathsf{Koz}_{@}}             
\newcommand{\Kozu}{\mathsf{Koz}_{\forall}}       
\newcommand{\Kozhu}{\mathsf{Koz}_{@,\forall}}    
\def\at#1{@_{#1}}                                
\def\dual#1{#1^{\partial}}                       
\newcommand{\bstar}{\Box^{*}}                    
\newcommand{\all}{[\forall]}                     
\newcommand{\some}{\langle\exists\rangle}        
\def\sep#1{#1^{\mathrm{sep}}}                    
\newcommand{\LI}{\mathcal{L}_{I}}                
\newcommand{\Lun}{L_{\mathrm{un}}}               
\newcommand{\Lnam}{L_{\mathrm{nam}}}             
\let\relsim\sim
\renewcommand{\sim}{\mathord{\relsim}}
\title{Completeness of Kozen's Axiomatisation of the Hybrid $\mu$-Calculus}
\author{Kuniaki Tamura\thanks{E-mail: \texttt{kuniaki.tamura@gmail.com}}\\
\small Independent Researcher\\
\small Ichikawa, Chiba, Japan}
\date{}
\begin{document}
\maketitle
\begin{abstract}
We show that Kozen's axiomatisation of the modal $\mu$-calculus is complete for the hybrid
$\mu$-calculus when augmented with five basic axioms and the necessitation rule for nominals
and satisfaction operators. The proof is a reduction to the Kozen--Walukiewicz completeness
theorem for the modal $\mu$-calculus, based on two ingredients: (1) a separation theorem,
proved within the deductive system, which removes the dependence of satisfaction subformulas on
the variables of enclosing fixpoint binders; and (2) a splitting translation with a locality lemma for $I$-bisimulations, which
allows us to redirect edges into named worlds. Because the separation argument uses only the
fact that a satisfaction formula holds at all worlds or at no world, the same method also
yields completeness of Kozen's axiomatisation with the universal modality, both on its own and
combined with nominals and satisfaction operators. More generally, Kripke completeness, the
finite model property, and decidability transfer from any Kripke complete extension of Kozen's
axiomatisation to its extension with the universal modality; the analogous transfer fails for
basic modal logic.
\end{abstract}

\section{Introduction}\label{sec:intro}
The modal $\mu$-calculus \cite{Kozen83} extends basic modal logic with least and greatest
fixpoint operators $\mu x$ and $\nu x$. Kozen \cite{Kozen83} proposed an elegant axiomatisation
$\Koz$ (originally in equational form; we use the usual Hilbert-style presentation), consisting
of classical propositional logic, the minimal modal logic $\mathsf{K}$, the prefixpoint axiom
$(\mathrm{Prefix})$ and Park's induction rule $(\mathrm{Ind})$: from $\alpha(\beta)\to\beta$ infer
$\mu x.\alpha(x)\to\beta$. Completeness of $\Koz$ remained open for more than a decade until
Walukiewicz \cite{Walukiewicz00} proved it; see \cite{ESV18,ALMT25} for subsequent proofs via
modal automata and cyclic sequent calculi, and \cite{ESV19} for a coalgebraic generalisation.

Hybrid logic adds \emph{nominals} (propositional symbols true at a unique world) and
\emph{satisfaction operators} $\at{i}$ (``holds at the world named $i$'') to modal logic.
Adding fixpoint operators yields hybrid $\mu$-calculi. Sattler and Vardi \cite{SV01} showed
that the hybrid $\mu$-calculus with converse and the universal modality is
$\textsc{ExpTime}$-complete (see also \cite{BLMV08}); because of converse, the finite model
property fails \cite{Streett82}. In \cite{Tamura13} the author proved a small model property for
the forward-only hybrid $\mu$-calculus (with nominals and $\at{i}$), and used the resulting bound
to give a complete Hilbert-style system. From the proof-theoretic viewpoint, however, that
system has two drawbacks: (1) instead of Park's rule $(\mathrm{Ind})$, it relies on a finitary
approximation rule $(\mu)$ (going back to \cite{JKS08}) whose bound comes from the external
small model theorem, as noted in \cite{ESV18}; and (2) it includes the non-orthodox
rules $(\mathrm{NAME})$, $(\mathrm{PASTE})$, and $(\mathrm{EQUAL})$ with side conditions on
fresh nominals. In basic hybrid logic without fixpoints, such rules are needed for pure
extensions, whereas over all Kripke frames they are admissible, so the orthodox Hilbert system
with basic $\at{i}$-axioms is already complete (see \cite{BtC06}). With fixpoints, Enqvist
\cite{Enqvist20} gave a cut-free circular sequent calculus for the hybrid $\mu$-calculus
(building on \cite{Stirling14}; see \cite{AELMV23,AEL24} for further cyclic systems for two-way
and first-order $\mu$-calculi), while Passy and Tinchev \cite{PT91} studied nominals in
combinatory PDL. Complete axiomatisations of the hybrid $\mu$-calculus based on Park's
induction rule are listed as a direction for future work in \cite[Section~11]{ESV18}. Whether
the direct hybrid counterpart of Kozen's axiomatisation is complete is a natural question that
has remained open (see \cite[Section~7]{Enqvist18}).

We answer this question affirmatively (Theorem~\ref{thm:hybrid-completeness}). By Kozen's
axiomatisation of the hybrid $\mu$-calculus, written $\Kozh$, we mean $\Koz$ (with schematic
letters ranging over hybrid formulas) augmented with five basic hybrid axiom schemes
$(\mathrm{K}_@)$, $(\mathrm{Agree})$, $(\mathrm{Back})$, $(\mathrm{Intro})$, $(\mathrm{Ref})$
and the rule $(\mathrm{Nec}_@)$ (from $\varphi$ infer $\at{i}\varphi$), with self-duality of
$\at{i}$ built into the syntax \cite{BtC06}. None of $(\mu)$, $(\mathrm{NAME})$,
$(\mathrm{PASTE})$, or $(\mathrm{EQUAL})$ is postulated; all of them become admissible
(Corollary~\ref{cor:admissible}).

\begin{figure}[t]
\centering
\includegraphics[width=\textwidth]{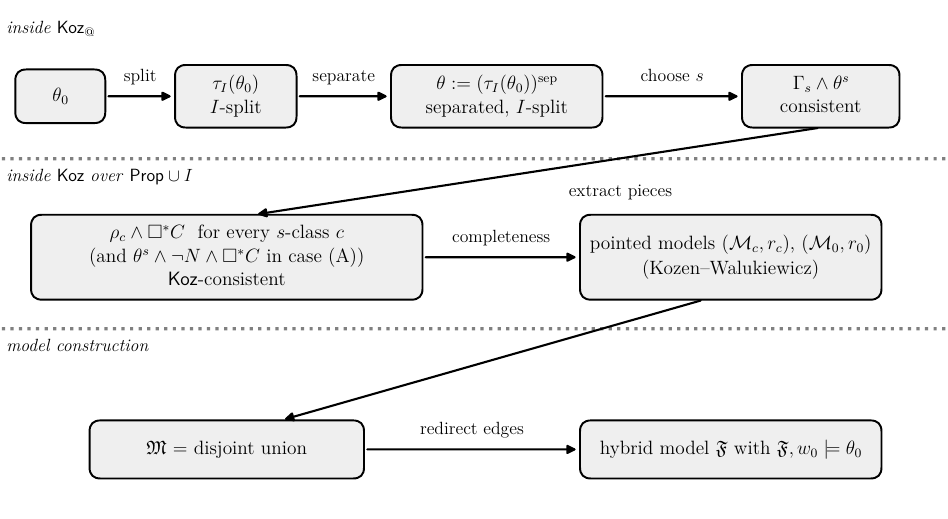}
\caption{Structure of the completeness proof (Theorem~\ref{thm:hybrid-completeness}).
First row: inside $\Kozh$ (Lemma~\ref{lem:tau}, Theorem~\ref{thm:sep-nf},
Lemma~\ref{lem:exhaustive}). Second row: inside $\Koz$ over $\Prop\cup I$; here
Theorem~\ref{thm:base} is used. Third row: the model construction of Steps~5--7; the locality
lemma (Lemma~\ref{lem:local}) shows that it is correct.}
\label{fig:overview}
\end{figure}

We reduce completeness of
$\Kozh$ directly to completeness of $\Koz$ \cite{Walukiewicz00}. Two obstacles must be
overcome:
\begin{enumerate}[(1)]
\item \emph{Fixpoint binders crossing satisfaction operators.}
A binder $\mu x$ or $\nu x$ may bind $x$ inside $\at{i}\beta(x)$, preventing us from guessing
the global truth values of $\at{i}$-subformulas in advance. We solve this inside $\Kozh$:
because the denotation of $\at{i}\beta(x)$ is either $\emptyset$ or the whole model and is
monotone in $x$, it switches at most once during fixpoint approximation
(Figure~\ref{fig:separation}). Using a \emph{pushing lemma} for global hypotheses
(Lemma~\ref{lem:push}), we prove the \emph{separation equivalence}
\[
\vdash\ \mu x.\alpha(x,\at{i}\beta(x))\ \leftrightarrow\ \theta_\bot\lor(g\land\theta_\top),
\]
where $\theta_\bot:=\mu x.\alpha(x,\bot)$, $\theta_\top:=\mu x.\alpha(x,\top)$, and
$g:=\at{i}\beta(\theta_\bot)$ (Theorem~\ref{thm:sep-mu}), and its $\nu$-dual. The switch is
thus decided once and for all at $\theta_\bot$. In the $\mu$-case, the equivalence can also be written as
$\vdash\mu x.\alpha(x,\at{i}\beta(x))\leftrightarrow\mu x.\alpha(x,g)$; this is
the Beki\'c principle \cite{Bekic84} together with the fact that a fixpoint over the
two-element lattice $\{\emptyset,W\}$ is reached after one step (Remark~\ref{rem:bekic}).
These separation equivalences transform every formula into a provably equivalent
\emph{separated} formula with no bound variables free inside $\at{i}$
(Theorem~\ref{thm:sep-nf}).
\item \emph{Uniqueness of nominals.}
Once satisfaction operators are eliminated by a consistent global sign assignment $\Gamma_s$
(which acts deductively like the finite guess in decision procedures \cite{SV01,BLMV08}),
$\Koz$ treats nominals in $I$ as ordinary propositional letters, so a nominal may hold at many
worlds or none. Before separation, we therefore apply a \emph{splitting translation} $\tau_I$
based on $\vdash\Diamond\sigma\leftrightarrow\Diamond(\neg N\land\sigma)\lor
\bigvee_{i\in I}(\Diamond i\land\at{i}\sigma)$, where $N:=\bigvee_{i\in I}i$
(Lemma~\ref{lem:split}). Splitting must come first: applied after separation, it would create new subformulas $\at{i}\tau_I(\sigma)$ in which bound variables may occur free; and Section~\ref{sec:example} shows that separation without splitting fails.
In an $I$-split formula, modal operators inspect unnamed successors via $\neg N$, while at
named successors they check only the nominal and leave the rest to $\at{i}\sigma$. Taking the
disjoint union of pointed $\Koz$-models for the nominal classes (and, if needed, an unnamed
root) and redirecting edges into named worlds to the roots of their classes produces a hybrid
model $\mathfrak{F}$ of quasi-forest shape (cf.\ \cite{SV01,BLMV08} and
Remark~\ref{rem:quasi-forest}); an \emph{$I$-bisimulation locality lemma}
(Lemma~\ref{lem:local}) shows that truth of $I$-split formulas is preserved
(Figure~\ref{fig:overview}).
\end{enumerate}
Finally, because separation uses only the abstract laws of global formulas
(Lemma~\ref{lem:global}), the same method yields completeness of Kozen's axiomatisation
$\Kozu$ for the modal $\mu$-calculus with the universal modality $\all$ \cite{GP92}
(Theorem~\ref{thm:universal-completeness}), as well as of the combined system $\Kozhu$ with
both $\at{i}$ and $\all$ (Theorem~\ref{thm:combined-completeness}). For the universal modality
the method gives more: Kripke completeness, the finite model property, and decidability transfer
from any Kripke complete extension $\mathsf{L}$ of $\Koz$ to its extension $\mathsf{L}_\forall$
with $\all$ (Theorem~\ref{thm:transfer}). In basic modal logic these transfers fail in general
(Remark~\ref{rem:transfer-fix}); the difference is that the $\mu$-calculus can express truth at
all reachable worlds.

\paragraph{Relation to circular proof systems.}
Enqvist notes that the initial guess of Sattler and Vardi corresponds to a series of cuts in a
sequent calculus \cite{Enqvist20}; the same observation is made for the two-way
$\mu$-calculus in \cite{AELMV23}. Our sign assignments $\Gamma_s$ play exactly this role inside
$\Kozh$ (Lemma~\ref{lem:exhaustive}). Enqvist also expects a cut-free finitary sequent calculus
for the hybrid $\mu$-calculus by the translation method of \cite{AL17}. However, the
intermediate system $\mathsf{Clo}$ of \cite{AL17} is incomplete \cite{Klo23} (see also \cite{ALMT25}), and Enqvist's
modal rule introduces a fresh nominal. To our knowledge, no completeness result for $\Kozh$
follows from these works.

\paragraph{Outline.}
Section~\ref{sec:prelim} introduces $\Kozh$, soundness, and derived rules.
Section~\ref{sec:separation} develops global formulas, proves the pushing lemma,
and establishes the separation theorem.
Section~\ref{sec:split-loc} develops the splitting translation and the locality lemma.
Section~\ref{sec:completeness} eliminates satisfaction operators and encodes nominals, proves completeness
of $\Kozh$, and explains through an example why splitting must precede separation.
Section~\ref{sec:universal} proves completeness for $\Kozu$ and $\Kozhu$, and the transfer theorem.
Section~\ref{sec:conclusion} discusses limits and open problems.
\section{Preliminaries}\label{sec:prelim}
This section fixes the syntax and semantics of the hybrid $\mu$-calculus,
introduces the deductive systems $\Koz$ and $\Kozh$, and collects the
derived rules used later. For general background on the modal
$\mu$-calculus, see \cite{Venema24}.
\subsection{Syntax}\label{sec:syntax}
Fix two disjoint countably infinite sets: the set $\Prop$ of \emph{propositional variables}
($p,q,x,y,z,\dots$) and the set $\Nom$ of \emph{nominals} ($i,j,k,\dots$). Formulas are in positive normal form.
\begin{definition}[Formulas]\label{def:syntax}
The formulas of the \emph{hybrid $\mu$-calculus} are generated by the grammar
\[
\varphi\ ::=\ \top \mid \bot \mid p \mid \neg p \mid i \mid \neg i \mid
(\varphi\lor\varphi) \mid (\varphi\land\varphi) \mid
\Diamond\varphi \mid \Box\varphi \mid \at{i}\varphi \mid
\mu x.\varphi \mid \nu x.\varphi ,
\]
where $p,x\in\Prop$, $i\in\Nom$, and the formation of $\mu x.\varphi$ and $\nu x.\varphi$ is
subject to the positivity condition that $\neg x$ does not occur in $\varphi$. Formulas of
the forms $\top,\bot,p,\neg p,i,\neg i$ are called \emph{literals}. The formulas of the \emph{modal $\mu$-calculus} are those generated without nominals and satisfaction operators (i.e., without $i$, $\neg i$, and $\at{i}\varphi$).
\end{definition}
Parentheses are omitted when no ambiguity arises.
For a formula $\varphi$, we write $\Sub(\varphi)$ for the set of subformulas of $\varphi$.
An occurrence of $x\in\Prop$ in $\varphi$ is \emph{bound} if it lies within the scope of a
fixpoint binder $\mu x$ or $\nu x$ in $\varphi$, and \emph{free} otherwise; nominals are
never bound. We write $\Free(\varphi)$ for the set of propositional variables occurring free
in $\varphi$, and $\Bound(\varphi)$ for the set of variables $x$ for which $\mu x$ or
$\nu x$ occurs in $\varphi$. Empty conjunctions and disjunctions are read as $\top$ and
$\bot$, respectively: $\bigwedge\emptyset:=\top$ and $\bigvee\emptyset:=\bot$.
A variable $x\in\Prop$ is \emph{positive} in $\varphi$ if $\neg x$ does not occur in
$\varphi$ (this is also true when $x\notin\Free(\varphi)\cup\Bound(\varphi)$).

When we write $\varphi(x_1,\dots,x_n)$, we assume that $x_1,\dots,x_n$ are distinct variables of
$\Prop$ which are not bound in $\varphi$ and are positive in $\varphi$. For formulas
$\psi_1,\dots,\psi_n$, $\varphi(\psi_1,\dots,\psi_n)$ denotes the result of substituting
$\psi_1,\dots,\psi_n$ simultaneously for all free occurrences of $x_1,\dots,x_n$ in $\varphi$.
We assume that this substitution is capture-free (no free variable of $\psi_k$ is bound in
$\varphi$ at an occurrence of $x_k$). If every bound variable stays positive,
$\varphi(\psi_1,\dots,\psi_n)$ is again a formula. In particular,
$\varphi(\neg x_1,\dots,\neg x_n)$ is a formula, because none of $x_1,\dots,x_n$ is bound in
$\varphi$.

The \emph{De Morgan dual} $\sim\varphi$ is defined by recursion on the size of $\varphi$
(every literal has size $1$; so $\varphi(\neg x)$ and $\varphi(x)$ have the same size):
\begin{align*}
\sim\top &:= \bot, & \sim p &:= \neg p, & \sim i &:= \neg i,\\
\sim\bot &:= \top, & \sim\neg p &:= p, & \sim\neg i &:= i,\\
\sim(\alpha\lor\beta) &:= \sim\alpha\land\sim\beta, &
\sim\Diamond\alpha &:= \Box\sim\alpha, &
\sim\mu x.\varphi(x) &:= \nu x.\dual{\varphi}(x),\\
\sim(\alpha\land\beta) &:= \sim\alpha\lor\sim\beta, &
\sim\Box\alpha &:= \Diamond\sim\alpha, &
\sim\nu x.\varphi(x) &:= \mu x.\dual{\varphi}(x),\\
\sim\at{i}\alpha &:= \at{i}\sim\alpha, & & & &
\end{align*}
where for a context $\varphi(x_1,\dots,x_n)$ we set
\[
\dual{\varphi}(x_1,\dots,x_n)\ :=\ \sim\varphi(\neg x_1,\dots,\neg x_n).
\]
In $\dual{\varphi}(x_1,\dots,x_n)$ each $x_k$ is again positive. By induction on size, the
following are syntactic identities:
\[
\sim\sim\varphi=\varphi,\qquad
\sim(\varphi(\psi_1,\dots,\psi_n))=\dual{\varphi}(\sim\psi_1,\dots,\sim\psi_n).
\]
We use the abbreviations
\[
\alpha\to\beta\ :=\ \sim\alpha\lor\beta,
\qquad
\alpha\leftrightarrow\beta\ :=\ (\alpha\to\beta)\land(\beta\to\alpha).
\]
A formula $\varphi$ is \emph{clean} if $\Free(\varphi)\cap\Bound(\varphi)=\emptyset$ and no
two different fixpoint binders in $\varphi$ bind the same variable. Formulas are taken modulo
$\alpha$-equivalence (renaming of bound variables); so instances of axiom schemes and rules are
also taken modulo $\alpha$-equivalence. We assume the following: all formulas are clean; bound
variables are different from the free variables of the other formulas in the same statement;
and when an operation copies a subformula (as in Sections~\ref{sec:separation} and~\ref{sec:split-loc}), the bound
variables in the copies are renamed.

\subsection{Semantics}
\begin{definition}[Kripke models and hybrid Kripke models]\label{def:semantics}
A \emph{Kripke model} (over a set $\mathcal{A}$ of atomic symbols) is a triple $\mathcal{M}=(W,R,V)$,
where $W$ is a non-empty set of \emph{worlds}, $R\subseteq W\times W$ is a binary
accessibility relation, and $V\colon\mathcal{A}\to\mathcal{P}(W)$ is a valuation. A
\emph{hybrid Kripke model} is a Kripke model $\mathcal{M}=(W,R,V)$ over $\Prop\cup\Nom$ such that
$V(i)$ is a singleton for every $i\in\Nom$.

Given a hybrid Kripke model $\mathcal{M}=(W,R,V)$, the denotation $[\![\varphi]\!]_V\subseteq W$ of a
formula $\varphi$ of the hybrid $\mu$-calculus is defined recursively by
\begin{align*}
[\![\top]\!]_V &= W, &
[\![\bot]\!]_V &= \emptyset,\\
[\![a]\!]_V &= V(a), &
[\![\neg a]\!]_V &= W\setminus V(a)\quad(a\in\Prop\cup\Nom),\\
[\![\alpha\lor\beta]\!]_V &= [\![\alpha]\!]_V\cup[\![\beta]\!]_V, &
[\![\alpha\land\beta]\!]_V &= [\![\alpha]\!]_V\cap[\![\beta]\!]_V,\\
[\![\Diamond\alpha]\!]_V &= \{w\in W\mid \exists v\in W\,(wRv\text{ and }v\in[\![\alpha]\!]_V)\},\\
[\![\Box\alpha]\!]_V &= \{w\in W\mid \forall v\in W\,(wRv\Rightarrow v\in[\![\alpha]\!]_V)\},\\
[\![\at{i}\alpha]\!]_V &= \begin{cases} W & \text{if }V(i)\subseteq[\![\alpha]\!]_V,\\
\emptyset & \text{otherwise},\end{cases}\\
[\![\mu x.\alpha]\!]_V &= \bigcap\{X\subseteq W\mid [\![\alpha]\!]_{V[x\mapsto X]}\subseteq X\},\\
[\![\nu x.\alpha]\!]_V &= \bigcup\{X\subseteq W\mid X\subseteq[\![\alpha]\!]_{V[x\mapsto X]}\},
\end{align*}
where $V[x\mapsto X]$ is defined by
  \[
  V[x\mapsto X](a):=\begin{cases}
  X & \text{if }a=x,\\
  V(a) & \text{otherwise}.
  \end{cases}
  \]
\end{definition}
So $\at{i}\alpha$ is true at all worlds of $\mathcal{M}$ or at no world; it depends only on whether
$\alpha$ is true at the world in $V(i)$. If $x$ is positive in $\varphi$, then the operator
  $X\mapsto\lbrack\!\lbrack\varphi\rbrack\!\rbrack_{V[x\mapsto X]}$
  is monotone on $(\mathcal{P}(W),\subseteq)$, that is,
  \[
  X\subseteq Y\ \Longrightarrow\
  \lbrack\!\lbrack\varphi\rbrack\!\rbrack_{V[x\mapsto X]}
  \subseteq
  \lbrack\!\lbrack\varphi\rbrack\!\rbrack_{V[x\mapsto Y]}
  \]
  (by induction on $\varphi$). So, by the Knaster--Tarski theorem,
$[\![\mu x.\alpha]\!]_V$ and $[\![\nu x.\alpha]\!]_V$ are the least and greatest fixpoints
of $X\mapsto[\![\alpha]\!]_{V[x\mapsto X]}$. Moreover,
$[\![\sim\varphi]\!]_V=W\setminus[\![\varphi]\!]_V$, and for every clean context
$\varphi(x_1,\dots,x_n)$ and formulas $\psi_1,\dots,\psi_n$,
\[
[\![\varphi(\psi_1,\dots,\psi_n)]\!]_V\ =\
[\![\varphi(x_1,\dots,x_n)]\!]_{V[x_1\mapsto[\![\psi_1]\!]_V,\dots,x_n\mapsto[\![\psi_n]\!]_V]}.
\]
We write $\mathcal{M},w\models\varphi$ for $w\in[\![\varphi]\!]_V$, read as ``$\varphi$ is true at world $w$ in $\mathcal{M}$''. A formula $\varphi$ is
\emph{satisfiable} (in a hybrid Kripke model) if $\mathcal{M},w\models\varphi$ for some hybrid Kripke
model $\mathcal{M}=(W,R,V)$ and some $w\in W$, and \emph{valid} (written $\models\varphi$) if
$\mathcal{M},w\models\varphi$ for every hybrid Kripke model $\mathcal{M}=(W,R,V)$ and every $w\in W$. For formulas of the modal $\mu$-calculus, we use
ordinary Kripke models over $\Prop$ and the same clauses (without nominals and $\at{i}$).

  \begin{remark}[Semantic reading of separation]\label{rem:sep-semantics}
  The separation equivalence of Theorem~\ref{thm:sep-mu},
  \[
  \theta\ \leftrightarrow\ \theta_\bot\lor(g\land\theta_\top),
  \]
  where $\theta:=\mu x.\alpha(x,\at{i}\beta(x))$,
  $\theta_\bot:=\mu x.\alpha(x,\bot)$, $\theta_\top:=\mu x.\alpha(x,\top)$,
  and $g:=\at{i}\beta(\theta_\bot)$,
  is already valid semantically. To decide which of the two least fixpoints
  $\theta_\bot$ and $\theta_\top$ gives the value of $\theta$, it suffices to
  evaluate the satisfaction subformula at $\theta_\bot$.

  Fix a hybrid Kripke model $\mathcal{M}=(W,R,V)$ and write
  \[
  F_e(X):=\lbrack\!\lbrack\alpha(x,e)\rbrack\!\rbrack_{V[x\mapsto X]}
  \quad(e\in\{\bot,\top\}),\qquad
  H(X):=\lbrack\!\lbrack\at{i}\beta(x)\rbrack\!\rbrack_{V[x\mapsto X]}
  \in\{\emptyset,W\}.
  \]
  The maps $F_\bot,F_\top,H$ are monotone. Put $D_\bot:=\operatorname{lfp}(F_\bot)$ and
  $D_\top:=\operatorname{lfp}(F_\top)$, the denotations of $\theta_\bot$ and $\theta_\top$,
  respectively. Since $F_\bot(X)\subseteq F_\top(X)$ for all $X$, monotonicity of least
  fixpoints gives $D_\bot\subseteq D_\top$.
  The denotation of $\theta$ is $D:=\operatorname{lfp}(F)$, where
  \[
  F(X):=\begin{cases}
  F_\bot(X)&\text{if }H(X)=\emptyset,\\
  F_\top(X)&\text{if }H(X)=W.
  \end{cases}
  \]
  By substitution, the denotation of $g$ is $H(D_\bot)$. We distinguish two cases.

  \smallskip\noindent\textit{Case 1: $H(D_\bot)=\emptyset$.}
  Then $F(D_\bot)=F_\bot(D_\bot)=D_\bot$. Thus $D_\bot$ is a fixpoint of $F$, so $D\subseteq D_\bot$.
  On the other hand, $F_\bot\leq F$ pointwise, so monotonicity of least
  fixpoints gives $D_\bot\subseteq D$. Hence $D=D_\bot$. Since $g$ is false throughout
  the model, the right-hand side of the equivalence also denotes $D_\bot$.

  \smallskip\noindent\textit{Case 2: $H(D_\bot)=W$.}
  Since $D_\bot\subseteq D_\top$, monotonicity of $H$ gives $H(D_\top)=W$. Thus
  $F(D_\top)=F_\top(D_\top)=D_\top$, so $D\subseteq D_\top$.
  On the other hand, $D_\bot\subseteq D$ by $F_\bot\leq F$, so $H(D)=W$.
  Hence $D=F(D)=F_\top(D)$, and the leastness of $D_\top$ gives $D_\top\subseteq D$.
  Thus $D=D_\top$. Since $g$ is true throughout the model, the right-hand side
  denotes $D_\bot\cup D_\top=D_\top$.

  This argument is an instance of the Beki\'c principle; see Remark~\ref{rem:bekic}.
  \end{remark}
\subsection{The deductive systems $\Koz$ and $\Kozh$}
\begin{definition}[The systems $\Koz$ and $\Kozh$]\label{def:kozh}
  In the following axiom schemes and rules, $\vdash$ denotes derivability in the system being defined.
Kozen's system $\Koz$ for the modal $\mu$-calculus consists of the axiom schemes
\begin{align*}
&(\mathrm{CT})\ \ \vdash\varphi,\quad\text{for every instance }\varphi\text{ of a classical propositional tautology}\footnotemark,\\
&(\mathrm{K})\ \ \vdash\ \Box(\varphi\to\psi)\to(\Box\varphi\to\Box\psi),\\
&(\mathrm{Prefix})\ \ \vdash\ \alpha(\mu x.\alpha(x))\to\mu x.\alpha(x),
\end{align*}
\footnotetext{Substitute arbitrary formulas for the propositional variables of the tautology.
Interpret negation in the original tautology as the De Morgan dual $\sim$ defined in Section~\ref{sec:syntax}.}%
together with the inference rules
\[
(\mathrm{MP})\ \ \frac{\vdash\varphi\qquad\vdash\varphi\to\psi}{\vdash\psi},\qquad
(\mathrm{Nec})\ \ \frac{\vdash\varphi}{\vdash\Box\varphi},\qquad
(\mathrm{Ind})\ \ \frac{\vdash\alpha(\beta)\to\beta}{\vdash\mu x.\alpha(x)\to\beta}.
\]
The system $\Kozh$ for the hybrid $\mu$-calculus consists of all axiom schemes and rules of
$\Koz$, with schematic letters ranging over all formulas of the hybrid $\mu$-calculus,
augmented with the hybrid axiom schemes
\begin{align*}
&(\mathrm{K}_@)\ \ \vdash\ \at{i}(\varphi\to\psi)\to(\at{i}\varphi\to\at{i}\psi) &
&(\mathrm{Agree})\ \ \vdash\ \at{j}\at{i}\varphi\to\at{i}\varphi\\
&(\mathrm{Back})\ \ \vdash\ \Diamond\at{i}\varphi\to\at{i}\varphi &
&(\mathrm{Intro})\ \ \vdash\ i\land\varphi\to\at{i}\varphi\\
&(\mathrm{Ref})\ \ \vdash\ \at{i}i
\end{align*}
and the necessitation rule
\[
(\mathrm{Nec}_@)\ \ \frac{\vdash\varphi}{\vdash\at{i}\varphi}.
\]
\end{definition}
\paragraph{Self-duality is built in.} By definition, $\sim\at{i}\varphi=\at{i}\sim\varphi$.
So self-duality of $\at{i}$, that is, the scheme
$\at{i}\varphi\leftrightarrow\sim\at{i}\sim\varphi$ (and its consequences
$\at{i}\varphi\lor\at{i}\sim\varphi$ and $\sim(\at{i}\varphi\land\at{i}\sim\varphi)$), is an
instance of $(\mathrm{CT})$. In practice this means: the contrapositive of a hybrid axiom is
again a formula about satisfaction operators. For example, $(\mathrm{Back})$ for $\sim\varphi$
gives, by contraposition, $\at{i}\varphi\to\Box\at{i}\varphi$; and $(\mathrm{Intro})$ for
$\sim\varphi$ gives the elimination principle below. Therefore five hybrid axioms are enough. Up
to this self-duality, they are the basic axioms of hybrid logic over all frames in
\cite{BtC06}.
\begin{lemma}[Derived hybrid principles]\label{lem:derived-hybrid}
The following are derivable in $\Kozh$ for all $i,j\in\Nom$ and all formulas $\varphi$:
\begin{align*}
&(\mathrm{Agree}^{\leftarrow})\ \ \at{i}\varphi\to\at{j}\at{i}\varphi &
&(\mathrm{Elim})\ \ i\land\at{i}\varphi\to\varphi\\
&(\mathrm{Sym})\ \ \at{i}j\leftrightarrow\at{j}i &
&(\mathrm{Nom})\ \ \at{i}j\land\at{j}\varphi\to\at{i}\varphi
\end{align*}
\end{lemma}
\begin{proof}
$(\mathrm{Agree}^{\leftarrow})$: the instance $\at{j}\at{i}\sim\varphi\to\at{i}\sim\varphi$
of $(\mathrm{Agree})$ has the contrapositive
$\sim\at{i}\sim\varphi\to\sim\at{j}\at{i}\sim\varphi$, and this is exactly
$\at{i}\varphi\to\at{j}\at{i}\varphi$.

$(\mathrm{Elim})$: the instance $i\land\sim\varphi\to\at{i}\sim\varphi$ of
$(\mathrm{Intro})$ has the contrapositive $\sim\at{i}\sim\varphi\to\neg i\lor\varphi$, and this
is exactly $\at{i}\varphi\to\neg i\lor\varphi$, which is propositionally equivalent to
$i\land\at{i}\varphi\to\varphi$.

$(\mathrm{Sym})$: by $(\mathrm{Intro})$, $\vdash i\to(j\to\at{j}i)$. By
$(\mathrm{Nec}_@)$ and $(\mathrm{K}_@)$, $\vdash\at{i}i\to\at{i}(j\to\at{j}i)$, so
$\vdash\at{i}(j\to\at{j}i)$ by $(\mathrm{Ref})$. By $(\mathrm{K}_@)$,
$\vdash\at{i}j\to\at{i}\at{j}i$, and $(\mathrm{Agree})$ gives $\vdash\at{i}j\to\at{j}i$. The
converse is the same with $i$ and $j$ exchanged.

$(\mathrm{Nom})$: by $(\mathrm{Elim})$, $\vdash j\land\at{j}\varphi\to\varphi$.
By $(\mathrm{CT})$, $(\mathrm{Nec}_@)$, and $(\mathrm{K}_@)$, if $\vdash\alpha\land\beta\to\gamma$,
then $\vdash\at{i}\alpha\land\at{i}\beta\to\at{i}\gamma$. Applying this to the preceding
implication gives $\vdash\at{i}j\land\at{i}\at{j}\varphi\to\at{i}\varphi$.
By $(\mathrm{Agree}^{\leftarrow})$, $\vdash\at{j}\varphi\to\at{i}\at{j}\varphi$.
Combining these two implications by $(\mathrm{CT})$ and $(\mathrm{MP})$ gives the desired conclusion.
\end{proof}
Below we use these derived principles by their names. So each hybrid axiom of $\Kozh$ is an
axiom of \cite[Table~1]{Tamura13} or one direction of such an axiom (in \cite{Tamura13},
$(\mathrm{Agree})$ is a biconditional); the other axioms there, including $(\mathrm{Bridge})$
(Remark~\ref{rem:bridge}), are derivable in $\Kozh$. The rules $(\mu)$, $(\mathrm{NAME})$,
$(\mathrm{PASTE})$, and $(\mathrm{EQUAL})$ of \cite{Tamura13} are \emph{not} in $\Kozh$.

We write $\vdash\varphi$ for derivability in $\Kozh$, and $\vdash_{\Koz}\varphi$ for
derivability in $\Koz$. (Note that if formulas were taken literally rather than modulo
$\alpha$-equivalence, $\vdash\mu x.\varphi(x)\leftrightarrow\mu y.\varphi(y)$ for $y$ not
occurring in $\varphi(x)$ would still follow immediately from $(\mathrm{Prefix})$ and
$(\mathrm{Ind})$, and dually for $\nu$.) A formula $\varphi$ is
\emph{$\Kozh$-consistent} (or simply \emph{consistent}) if $\nvdash\sim\varphi$, and a
formula $\alpha$ of the modal $\mu$-calculus is \emph{$\Koz$-consistent} if
$\nvdash_{\Koz}\sim\alpha$.

\begin{remark}[Multi-modal languages]\label{rem:multimodal}
The modal $\mu$-calculus is often formulated with a set $\mathsf{Act}$ of actions and a pair of
modalities $\Diamond_a$ and $\Box_a$ for each $a\in\mathsf{Act}$.\footnote{See, e.g., Venema~\cite[Definition~2.2]{Venema24} and Walukiewicz~\cite[Section~2]{Walukiewicz00}.}
For simplicity, we work with a single action and write $\Diamond$ and $\Box$.
The definitions extend directly, and the completeness proofs in Sections~\ref{sec:completeness}
and~\ref{sec:universal} can be carried out using only the finitely many actions in the input
formula. Theorem~\ref{thm:base} already holds in the multi-modal setting. For the finite-action
version of the transfer theorem, see the discussion following Theorem~\ref{thm:transfer}.
\end{remark}

We use the completeness theorem for $\Koz$ in the following form.
\begin{theorem}[Kozen--Walukiewicz {\cite{Walukiewicz00}}; see also {\cite{ESV18,ALMT25}}]\label{thm:base}
If a formula $\varphi$ of the modal $\mu$-calculus is unsatisfiable, then $\vdash_{\Koz}\sim\varphi$.
\end{theorem}
  Walukiewicz \cite{Walukiewicz00} proved completeness for Kozen's original equational
  axiomatisation \cite{Kozen83}. The standard translation into the Hilbert-style system
  $\Koz$ of Definition~\ref{def:kozh} yields Theorem~\ref{thm:base}.
\begin{lemma}[Soundness]\label{lem:soundness}
If $\vdash\varphi$, then $\varphi$ is true at every world of every hybrid Kripke model.
\end{lemma}
\begin{proof}
Let $\mathcal{M}=(W,R,V)$ be a hybrid Kripke model. We show $[\![\varphi]\!]_V=W$ by induction on a
$\Kozh$-derivation of $\varphi$. $(\mathrm{CT})$: by
$[\![\sim\chi]\!]_V=W\setminus[\![\chi]\!]_V$ and the Boolean clauses for
$\top,\bot,\lor,\land$. $(\mathrm{K})$, $(\mathrm{MP})$, $(\mathrm{Nec})$: standard.

For $(\mathrm{Prefix})$, let $F(X):=[\![\alpha(x)]\!]_{V[x\mapsto X]}$ and
$D:=[\![\mu x.\alpha(x)]\!]_V$. By the substitution property and the Knaster--Tarski
theorem, $[\![\alpha(\mu x.\alpha(x))]\!]_V=F(D)=D$, so
$[\![\alpha(\mu x.\alpha(x))\to\mu x.\alpha(x)]\!]_V=W$. For $(\mathrm{Ind})$, if
$[\![\alpha(\beta)\to\beta]\!]_V=W$, then $F([\![\beta]\!]_V)=[\![\alpha(\beta)]\!]_V\subseteq[\![\beta]\!]_V$;
since $D$ is the least prefixpoint of $F$, $D\subseteq[\![\beta]\!]_V$, so
$[\![\mu x.\alpha(x)\to\beta]\!]_V=W$.

For the hybrid axioms and $(\mathrm{Nec}_@)$, write $V(i)=\{w_i\}$ for each $i\in\Nom$, so
that $[\![\at{i}\chi]\!]_V$ is $W$ if $w_i\in[\![\chi]\!]_V$ and $\emptyset$ otherwise.
Validity of $(\mathrm{K}_@)$, $(\mathrm{Agree})$, $(\mathrm{Intro})$, and
$(\mathrm{Ref})$, and preservation of truth in $\mathcal{M}$ by $(\mathrm{Nec}_@)$, follow directly from
this. For
$(\mathrm{Back})$, if $w\in[\![\Diamond\at{i}\varphi]\!]_V$, then there is $v\in W$ with
$wRv$ and $v\in[\![\at{i}\varphi]\!]_V$; hence $[\![\at{i}\varphi]\!]_V\neq\emptyset$, so
$[\![\at{i}\varphi]\!]_V=W$ and $w\in[\![\at{i}\varphi]\!]_V$.
\end{proof}
\subsection{Derived rules}\label{sec:derived}
The following facts are standard for $\Koz$. We repeat the short proofs,
because contexts may now contain satisfaction operators.
\begin{lemma}[$\nu$-rules and monotonicity]\label{lem:basic}
\begin{enumerate}
\item $\vdash\nu x.\alpha(x)\to\alpha(\nu x.\alpha(x))$.
\item If $\vdash\beta\to\alpha(\beta)$, then $\vdash\beta\to\nu x.\alpha(x)$.
\item If $\vdash\alpha_k\to\beta_k$ for $k=1,\dots,n$, then
$\vdash\gamma(\alpha_1,\dots,\alpha_n)\to\gamma(\beta_1,\dots,\beta_n)$.
As in Section~\ref{sec:syntax}, both substitutions in the conclusion are assumed to be capture-free.
\end{enumerate}
\end{lemma}
\begin{proof}
(1) The instance of $(\mathrm{Prefix})$ for $\dual{\alpha}$ is
$\dual{\alpha}(\mu x.\dual{\alpha}(x))\to\mu x.\dual{\alpha}(x)$. Since
$\mu x.\dual{\alpha}(x)=\sim\nu x.\alpha(x)$ and
$\dual{\alpha}(\sim\nu x.\alpha(x))=\sim\alpha(\nu x.\alpha(x))$, this is the formula
$\sim\alpha(\nu x.\alpha(x))\to\sim\nu x.\alpha(x)$. Contraposition by $(\mathrm{CT})$
gives (1).

(2) From $\vdash\beta\to\alpha(\beta)$ we get $\vdash\sim\alpha(\beta)\to\sim\beta$, that is,
$\vdash\dual{\alpha}(\sim\beta)\to\sim\beta$. By $(\mathrm{Ind})$,
$\vdash\mu x.\dual{\alpha}(x)\to\sim\beta$, that is, $\vdash\sim\nu x.\alpha(x)\to\sim\beta$.
Contraposition gives (2).

(3) By induction on $\gamma$, for an arbitrary number of parameters. Write
$\vec\alpha=(\alpha_1,\dots,\alpha_n)$ and $\vec\beta=(\beta_1,\dots,\beta_n)$.
\emph{Case $\gamma=x_k$:} this is the hypothesis. \emph{Case $\gamma$ a literal other than
the $x_k$:} trivial. \emph{Cases $\lor,\land$:} by the induction hypothesis and
$(\mathrm{CT})$.
\emph{Case $\gamma=\Box\gamma'$:} apply $(\mathrm{Nec})$ and $(\mathrm{K})$ to the
induction hypothesis $\vdash\gamma'(\vec\alpha)\to\gamma'(\vec\beta)$.
\emph{Case $\gamma=\Diamond\gamma'$:} apply $(\mathrm{Nec})$ and $(\mathrm{K})$ to the
contrapositive $\vdash\sim\gamma'(\vec\beta)\to\sim\gamma'(\vec\alpha)$, and contrapose
again, using $\sim\Box\sim\chi=\Diamond\chi$.
\emph{Case $\gamma=\at{j}\gamma'$:} apply $(\mathrm{Nec}_@)$ and $(\mathrm{K}_@)$ to the
induction hypothesis.
\emph{Case $\gamma=\mu y.\delta(y,\vec x)$:} put $\theta:=\mu y.\delta(y,\vec\beta)$. By the
induction hypothesis for $\delta$, $\vdash\delta(\theta,\vec\alpha)\to\delta(\theta,\vec\beta)$, and
by $(\mathrm{Prefix})$, $\vdash\delta(\theta,\vec\beta)\to\theta$. Hence
$\vdash\delta(\theta,\vec\alpha)\to\theta$, and $(\mathrm{Ind})$ gives
$\vdash\mu y.\delta(y,\vec\alpha)\to\theta$.
\emph{Case $\gamma=\nu y.\delta(y,\vec x)$:} put $\theta:=\nu y.\delta(y,\vec\alpha)$. By (1),
$\vdash \theta\to\delta(\theta,\vec\alpha)$, and by the induction hypothesis,
$\vdash\delta(\theta,\vec\alpha)\to\delta(\theta,\vec\beta)$. Hence $\vdash \theta\to\delta(\theta,\vec\beta)$,
and (2) gives $\vdash \theta\to\nu y.\delta(y,\vec\beta)$.
\end{proof}

In Theorem~\ref{thm:sep-nf} and Lemma~\ref{lem:tau}(2), however, we need to replace a subformula
by a provably equivalent one \emph{under} a binder $\eta x$ that may bind free occurrences of $x$
in the subformula. For this we need closure of $\Kozh$ under uniform substitution.

A \emph{substitution} is a map $\sigma$ from a finite set $\mathrm{dom}(\sigma)\subseteq\Prop$ to
formulas. The formula $\varphi\sigma$ is obtained from $\varphi$ as follows. First rename the
bound variables of $\varphi$, so that none of them is in $\mathrm{dom}(\sigma)$ or free in some
$\sigma(p)$. Then replace every free occurrence of $p\in\mathrm{dom}(\sigma)$ by $\sigma(p)$, and
every free occurrence of the literal $\neg p$ by $\sim\sigma(p)$. Bound variables stay positive,
so $\varphi\sigma$ is a formula. By induction on $\varphi$ we have the syntactic identities
\[
(\sim\varphi)\sigma=\sim(\varphi\sigma),\qquad
\bigl(\varphi(\psi_1,\dots,\psi_n)\bigr)\sigma=(\varphi\sigma)(\psi_1\sigma,\dots,\psi_n\sigma),
\]
where in the second identity $x_1,\dots,x_n\notin\mathrm{dom}(\sigma)$ and no $x_k$ occurs free
in any $\sigma(p)$ (up to $\alpha$-equivalence). Without the second condition, the identity can fail. For example, take $\varphi(x)=x\lor p$,
$\psi=\bot$, and $\sigma=\{p\mapsto x\}$. Then
\begin{align*}
  \bigl(\varphi(\bot)\bigr)\sigma &= (\bot\lor p)\sigma = \bot\lor x,\\
  (\varphi\sigma)(\bot\sigma) &= (x\lor x)(\bot) = \bot\lor\bot.
\end{align*}
On the right, the substitution of $\bot$ also replaces the occurrence of $x$ introduced by $\sigma$. Nominals are never substituted.
\begin{lemma}[Uniform substitution]\label{lem:subst}
If $\vdash\varphi$, then $\vdash\varphi\sigma$ for every substitution $\sigma$.
\end{lemma}
\begin{proof}
By induction on a $\Kozh$-derivation of $\varphi$. We may assume that its bound variables are
not in $\mathrm{dom}(\sigma)$ and not free in any $\sigma(p)$; in particular, the fixpoint
variable $x$ of each application of $(\mathrm{Prefix})$ and $(\mathrm{Ind})$ is chosen fresh in this
sense, so the second identity applies. Applying $\sigma$ preserves instances of $(\mathrm{CT})$, $(\mathrm{K})$, and the hybrid axiom
schemes, as well as applications of $(\mathrm{MP})$, $(\mathrm{Nec})$, and $(\mathrm{Nec}_@)$. By the second identity above, the instance
$\alpha(\mu x.\alpha(x))\to\mu x.\alpha(x)$ of $(\mathrm{Prefix})$ is mapped to
$(\alpha\sigma)(\mu x.(\alpha\sigma)(x))\to\mu x.(\alpha\sigma)(x)$, which is again an
instance of $(\mathrm{Prefix})$. An application of $(\mathrm{Ind})$ with premise $\alpha(\beta)\to\beta$ is
mapped to an application with premise $(\alpha\sigma)(\beta\sigma)\to\beta\sigma$ and conclusion
$\mu x.(\alpha\sigma)(x)\to\beta\sigma$.
\end{proof}

Let $\chi(z)$ be a formula in which $z$ is positive and occurs exactly at the positions to be
replaced. We write $\chi[\alpha/z]$ for the result of replacing these occurrences of $z$ by
$\alpha$ \emph{without} renaming the binders of $\chi$; so free variables of $\alpha$ may become
bound. We assume that $\chi[\alpha/z]$ and $\chi[\beta/z]$ are formulas (that is, the variables
bound in $\chi$ stay positive).
\begin{lemma}[Replacement of equivalents]\label{lem:repl-equiv}
If $\vdash\alpha\to\beta$, then $\vdash\chi[\alpha/z]\to\chi[\beta/z]$. In particular, if
$\vdash\alpha\leftrightarrow\beta$, then $\vdash\chi[\alpha/z]\leftrightarrow\chi[\beta/z]$.
\end{lemma}
\begin{proof}
By induction on $\chi$, simultaneously for all $\alpha,\beta$. The cases $z$, literals,
$\lor$, $\land$, $\Diamond$, $\Box$, and $\at{j}$ are as in Lemma~\ref{lem:basic}(3).
\emph{Case $\chi=\mu x.\delta$.} Put $\theta:=\mu x.\delta[\beta/z]$. By the induction hypothesis,
$\vdash\delta[\alpha/z]\to\delta[\beta/z]$, where $x$ may occur free on both sides. By
Lemma~\ref{lem:subst} with $\sigma=\{x\mapsto \theta\}$,
$\vdash\delta[\alpha/z](\theta)\to\delta[\beta/z](\theta)$, where $\delta[\alpha/z](\theta)$ and
$\delta[\beta/z](\theta)$ are obtained by substituting $\theta$ for the free occurrences of $x$ in
$\delta[\alpha/z]$ and $\delta[\beta/z]$, respectively. By $(\mathrm{Prefix})$,
$\vdash\delta[\beta/z](\theta)\to \theta$. Hence $\vdash\delta[\alpha/z](\theta)\to \theta$, and $(\mathrm{Ind})$
gives $\vdash\mu x.\delta[\alpha/z]\to \theta$.
\emph{Case $\chi=\nu x.\delta$.} Dually, put $\theta:=\nu x.\delta[\alpha/z]$; use
Lemma~\ref{lem:basic}(1), Lemma~\ref{lem:subst} with $\sigma=\{x\mapsto \theta\}$, and
Lemma~\ref{lem:basic}(2).
\end{proof}
Thus provably equivalent formulas can replace one another in positive positions, even under
fixpoint binders that bind their free variables, provided both resulting expressions are formulas.

\section{Separation}\label{sec:separation}
\subsection{Global formulas}\label{sec:global}
A formula $\at{i}\chi$ is true at all worlds or at no world. So conjunctions of such formulas
can be pushed deductively through modal operators, satisfaction operators, and fixpoint
binders. This is the content of this subsection.
\begin{definition}[Global formulas]\label{def:global}
A \emph{global formula} is a finite conjunction of formulas of the form $\at{i}\chi$. The
empty conjunction $\top$ is global. Note that if $g=\at{i}\chi$, then
$\sim g=\at{i}\sim\chi$ is again global.
\end{definition}
\begin{lemma}[Basic properties of global formulas]\label{lem:global}
Let $g$ be a global formula. For all $j\in\Nom$ and all formulas $\alpha,\beta,\delta$:
\begin{enumerate}
\item $\vdash g\to\Box g$.
\item $\vdash g\to\at{j}g$.
\item $\vdash g\land\Diamond\delta\to\Diamond(g\land\delta)$ and
$\vdash g\land\Box\delta\to\Box(g\land\delta)$.
\item $\vdash g\land\at{j}\delta\to\at{j}(g\land\delta)$.
\item If $\vdash g\land\alpha\to\beta$, then $\vdash g\land\at{j}\alpha\to\at{j}\beta$.
\end{enumerate}
\end{lemma}
\begin{proof}
(1) First let $g=\at{i}\chi$. The instance of $(\mathrm{Back})$ for $\sim\chi$ is
$\Diamond\at{i}\sim\chi\to\at{i}\sim\chi$. Its contrapositive is
$\sim\at{i}\sim\chi\to\sim\Diamond\at{i}\sim\chi$. Since $\sim\at{i}\sim\chi=\at{i}\chi$ and
$\sim\Diamond\at{i}\sim\chi=\Box\at{i}\chi$, this is $\at{i}\chi\to\Box\at{i}\chi$. For a
conjunction $g=g_1\land\dots\land g_m$ use $\vdash\Box g_1\land\dots\land\Box g_m\to\Box g$,
which follows from $(\mathrm{CT})$, $(\mathrm{Nec})$, and $(\mathrm{K})$.

(2) For $g=\at{i}\chi$ this is $(\mathrm{Agree}^{\leftarrow})$
(Lemma~\ref{lem:derived-hybrid}). For a
conjunction use $\vdash\at{j}g_1\land\dots\land\at{j}g_m\to\at{j}g$, which follows from
$(\mathrm{CT})$, $(\mathrm{Nec}_@)$, and $(\mathrm{K}_@)$.

(3) Applying $(\mathrm{Nec})$ and $(\mathrm{K})$ to the tautology
$g\to(\delta\to g\land\delta)$ gives $\vdash\Box g\land\Box\delta\to\Box(g\land\delta)$.
Applying them to the tautology $g\to(\sim(g\land\delta)\to\sim\delta)$ and contraposing gives
$\vdash\Box g\land\Diamond\delta\to\Diamond(g\land\delta)$. Combine both with (1).

(4) Applying $(\mathrm{Nec}_@)$ and $(\mathrm{K}_@)$ to $g\to(\delta\to g\land\delta)$ gives
$\vdash\at{j}g\land\at{j}\delta\to\at{j}(g\land\delta)$. Combine with (2).

(5) Applying $(\mathrm{Nec}_@)$ and $(\mathrm{K}_@)$ to $\vdash g\to(\alpha\to\beta)$ gives
$\vdash\at{j}g\land\at{j}\alpha\to\at{j}\beta$. Combine with (2).
\end{proof}

\begin{lemma}[Pushing lemma]\label{lem:push}
Let $g$ be a global formula, let $\varphi(x_1,\dots,x_n)$ be a formula in which every $x_k$
is positive, and let $\gamma_1,\dots,\gamma_n$ be formulas. Assume that no bound variable of
$\varphi$ occurs free in $g$ or in any $\gamma_k$. Then
\[
\vdash\ g\land\varphi(\gamma_1,\dots,\gamma_n)\ \to\ \varphi(g\land\gamma_1,\dots,g\land\gamma_n).
\]
\end{lemma}
\begin{proof}
By induction on $\varphi$, simultaneously for all $g$, all parameter lists, and all
$\vec\gamma$. We write $g\land\vec\gamma$ for
$(g\land\gamma_1,\dots,g\land\gamma_n)$.

\emph{Case $\varphi=x_k$:} both sides are $g\land\gamma_k$.
\emph{Case $\varphi$ a literal other than the $x_k$} (that is, $\top$, $\bot$, $p$, $\neg p$, $i$, $\neg i$):
$\vdash g\land\varphi\to\varphi$ by $(\mathrm{CT})$.
\emph{Cases $\varphi=\varphi'\lor\varphi''$ and $\varphi=\varphi'\land\varphi''$:} by the
induction hypothesis and $(\mathrm{CT})$.

\emph{Case $\varphi=\Diamond\varphi'$:} by Lemma~\ref{lem:global}(3),
$\vdash g\land\Diamond\varphi'(\vec\gamma)\to\Diamond(g\land\varphi'(\vec\gamma))$. By the
induction hypothesis $\vdash g\land\varphi'(\vec\gamma)\to\varphi'(g\land\vec\gamma)$ and
Lemma~\ref{lem:basic}(3) for the context $\Diamond(\cdot)$,
$\vdash\Diamond(g\land\varphi'(\vec\gamma))\to\Diamond\varphi'(g\land\vec\gamma)$.
\emph{Case $\varphi=\Box\varphi'$:} the same, with the second half of Lemma~\ref{lem:global}(3).
\emph{Case $\varphi=\at{j}\varphi'$:} the same, with Lemma~\ref{lem:global}(4).

\emph{Case $\varphi=\mu y.\delta(y,\vec x)$:} put $\theta:=\mu y.\delta(y,g\land\vec\gamma)$. We
show $\vdash\mu y.\delta(y,\vec\gamma)\to(g\to \theta)$.
To apply $(\mathrm{Ind})$, we show that $g\to\theta$ is a prefixpoint of
$\delta(\,\cdot\,,\vec\gamma)$. We use the induction hypothesis for $\delta$ with the
$n+1$ parameters $y,\vec x$. The variable $y$ is positive in $\delta$, and no bound
variable of $\delta$ occurs free in $g\to\theta$, since its free variables come from
$g$, $\vec\gamma$, and the clean formula $\varphi$.
\begin{enumerate}[(i)]
\item By the induction hypothesis for $\delta(y,\vec x)$, with the formula $g\to \theta$
substituted for $y$ and $\vec\gamma$ for $\vec x$:
$\vdash g\land\delta(g\to \theta,\vec\gamma)\to\delta(g\land(g\to \theta),\,g\land\vec\gamma)$.
\item By $(\mathrm{CT})$, $\vdash g\land(g\to \theta)\to \theta$. By Lemma~\ref{lem:basic}(3),
$\vdash\delta(g\land(g\to \theta),\,g\land\vec\gamma)\to\delta(\theta,\,g\land\vec\gamma)$.
\item By $(\mathrm{Prefix})$, $\vdash\delta(\theta,\,g\land\vec\gamma)\to \theta$.
\item From (i)--(iii), $\vdash g\land\delta(g\to \theta,\vec\gamma)\to \theta$, that is,
$\vdash\delta(g\to \theta,\vec\gamma)\to(g\to \theta)$.
\item By $(\mathrm{Ind})$, $\vdash\mu y.\delta(y,\vec\gamma)\to(g\to \theta)$.
\end{enumerate}

\emph{Case $\varphi=\nu y.\delta(y,\vec x)$:} put $\theta:=\nu y.\delta(y,\vec\gamma)$. We show
$\vdash g\land \theta\to\nu y.\delta(y,g\land\vec\gamma)$.
As in the $\mu$-case, no bound variable of $\delta$ occurs free in $\theta$.
\begin{enumerate}[(i)]
\item By Lemma~\ref{lem:basic}(1), $\vdash \theta\to\delta(\theta,\vec\gamma)$, hence
$\vdash g\land \theta\to g\land\delta(\theta,\vec\gamma)$.
\item By the induction hypothesis for $\delta(y,\vec x)$,
$\vdash g\land\delta(\theta,\vec\gamma)\to\delta(g\land \theta,\,g\land\vec\gamma)$.
\item From (i) and (ii), $\vdash g\land \theta\to\delta(g\land \theta,\,g\land\vec\gamma)$. This is
the premise of Lemma~\ref{lem:basic}(2) for $\psi:=g\land \theta$ and the context
$\delta(\,\cdot\,,g\land\vec\gamma)$.
\item Hence $\vdash g\land \theta\to\nu y.\delta(y,g\land\vec\gamma)$. \qedhere
\end{enumerate}
\end{proof}

\begin{lemma}[Replacement under a global hypothesis]\label{lem:replace}
Let $g$ and $\varphi(x_1,\dots,x_n)$ satisfy the hypotheses of Lemma~\ref{lem:push}, and
assume that no bound variable of $\varphi$ occurs free in $g$, $\alpha_k$, or $\beta_k$. If
$\vdash g\land\alpha_k\to\beta_k$ for $k=1,\dots,n$, then
\[
\vdash\ g\land\varphi(\alpha_1,\dots,\alpha_n)\ \to\ \varphi(\beta_1,\dots,\beta_n).
\]
\end{lemma}
\begin{proof}
By Lemma~\ref{lem:push}, $\vdash g\land\varphi(\vec\alpha)\to\varphi(g\land\vec\alpha)$. By
the hypothesis and Lemma~\ref{lem:basic}(3),
$\vdash\varphi(g\land\vec\alpha)\to\varphi(\vec\beta)$.
\end{proof}
\subsection{Separation theorem}
\begin{figure}[t]
\centering
\includegraphics[width=0.85\textwidth]{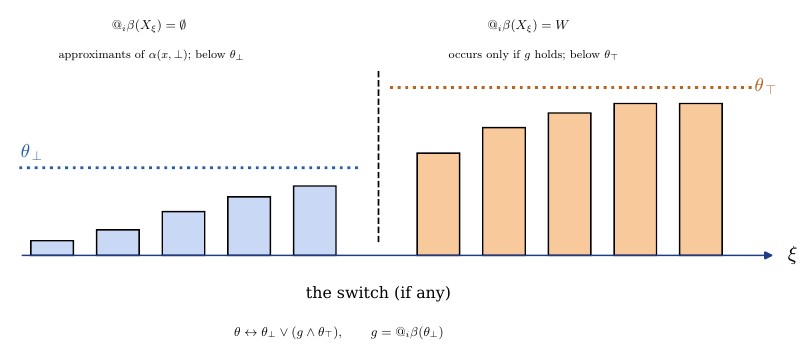}
\caption{Why Theorem~\ref{thm:sep-mu} holds semantically. On the approximants $X_\xi$ of
$\theta=\mu x.\alpha(x,\at{i}\beta(x))$, the value of $\at{i}\beta(X_\xi)$ is $\emptyset$ or the
whole model, and it is monotone in $\xi$; so it switches at most once. Before the switch, the
approximants are those of $\alpha(x,\bot)$, and they are below $\theta_\bot$. A switch happens only if
$g=\at{i}\beta(\theta_\bot)$ holds, and after the switch the approximants are below $\theta_\top$. The theorem
proves this inside $\Kozh$.}
\label{fig:separation}
\end{figure}

The denotation of $\at{i}\beta(x)$ is the whole model or the empty set, and it is monotone in
$x$. So, in a fixpoint iteration, it is a Boolean parameter which switches at most once
(Figure~\ref{fig:separation}). The next theorem proves this inside $\Kozh$. It is the core of
the first half of our proof.
\begin{theorem}[Separation, $\mu$-case]\label{thm:sep-mu}
Let $\alpha(x,z)$ be a formula in which $x$ and $z$ are positive, and let $\beta(x)$ be a
formula in which $x$ is positive. Then
\[
\vdash\ \theta\ \leftrightarrow\ \mu x.\alpha(x,g)
\qquad\text{and}\qquad
\vdash\ \theta\ \leftrightarrow\ \theta_\bot\lor(g\land\theta_\top),
\]
where $\theta:=\mu x.\alpha(x,\at{i}\beta(x))$, $\theta_\bot:=\mu x.\alpha(x,\bot)$,
$\theta_\top:=\mu x.\alpha(x,\top)$, and $g:=\at{i}\beta(\theta_\bot)$.
\end{theorem}
\begin{proof}
Put $\theta_g:=\mu x.\alpha(x,g)$.

\smallskip\noindent\emph{Step 1: $\vdash\theta_g\to\theta$.}
We first compare $\theta_\bot$ with $\theta$. By monotonicity (Lemma~\ref{lem:basic}(3))
and $(\mathrm{Prefix})$, respectively,
\[
\vdash\alpha(\theta,\bot)\to\alpha(\theta,\at{i}\beta(\theta)),\qquad
\vdash\alpha(\theta,\at{i}\beta(\theta))\to\theta.
\]
Composing these implications gives the premise of
\[
\frac{\vdash\alpha(\theta,\bot)\to\theta}{\vdash\theta_\bot\to\theta}
\;(\mathrm{Ind}).
\]
Monotonicity in the context $\at{i}\beta(\cdot)$ now gives $\vdash g\to\at{i}\beta(\theta)$.
Using monotonicity again, we obtain
\[
\vdash\alpha(\theta,g)\to\alpha(\theta,\at{i}\beta(\theta)).
\]
Compose this with the same $(\mathrm{Prefix})$ implication above and apply
\[
\frac{\vdash\alpha(\theta,g)\to\theta}{\vdash\theta_g\to\theta}
\;(\mathrm{Ind}).
\]

\smallskip\noindent\emph{Step 2: $\vdash\at{i}\beta(\theta_g)\to g$.}
The formula $\sim g=\at{i}\sim\beta(\theta_\bot)$ is global. Under this global hypothesis,
we can replace $g$ by $\bot$ in the positive context $\at{i}\beta(\mu x.\alpha(x,z))$.
Specifically, Lemma~\ref{lem:replace} gives
\[
\frac{\vdash (\sim g\land g)\to\bot}
     {\vdash (\sim g\land\at{i}\beta(\theta_g))\to\at{i}\beta(\theta_\bot)}
\;(\text{Lemma~\ref{lem:replace}}).
\]
The premise is propositional and the right-hand side of the conclusion is $g$.
Thus $(\mathrm{CT})$ gives $\vdash\at{i}\beta(\theta_g)\to g$.

\smallskip\noindent\emph{Step 3: $\vdash\theta\to\theta_g$.}
Step~2 and monotonicity give the first implication below; $(\mathrm{Prefix})$ gives the second:
\[
\vdash\alpha(\theta_g,\at{i}\beta(\theta_g))\to\alpha(\theta_g,g),\qquad
\vdash\alpha(\theta_g,g)\to\theta_g.
\]
Their composition gives the premise of
\[
\frac{\vdash\alpha(\theta_g,\at{i}\beta(\theta_g))\to\theta_g}
     {\vdash\theta\to\theta_g}
\;(\mathrm{Ind}).
\]
Together with Step~1, this proves the first equivalence.

\smallskip\noindent\emph{Step 4: $\vdash\theta_g\leftrightarrow\theta_\bot\lor(g\land\theta_\top)$.}
Since $\vdash\bot\to g$ and $\vdash g\to\top$, monotonicity in the context
$\mu x.\alpha(x,z)$ gives
\[
\vdash\theta_\bot\to\theta_g,\qquad \vdash\theta_g\to\theta_\top.
\]
In the same context, apply Lemma~\ref{lem:replace} to $\vdash(\sim g\land g)\to\bot$
and $\vdash(g\land\top)\to g$, with global hypotheses $\sim g$ and $g$, respectively. This gives
\[
\vdash(\sim g\land\theta_g)\to\theta_\bot,\qquad
\vdash(g\land\theta_\top)\to\theta_g.
\]
Together, the four implications show that $\theta_g$ agrees with $\theta_\bot$ under $\sim g$
and with $\theta_\top$ under $g$. The desired equivalence follows by
$(\mathrm{CT})$, and the first equivalence then gives the second.
\end{proof}

\begin{corollary}[Separation, $\nu$-case]\label{cor:sep-nu}
Let $\alpha(x,z)$ and $\beta(x)$ be as in Theorem~\ref{thm:sep-mu}. Then
\[
\vdash\ \theta'\ \leftrightarrow\ \theta'_\top\land(h\lor\theta'_\bot),
\]
where $\theta':=\nu x.\alpha(x,\at{i}\beta(x))$, $\theta'_\top:=\nu x.\alpha(x,\top)$,
$\theta'_\bot:=\nu x.\alpha(x,\bot)$, and $h:=\at{i}\beta(\theta'_\top)$.
\end{corollary}
\begin{proof}
Recall from Section~\ref{sec:prelim} that $\dual{\alpha}(x,z)=\sim\alpha(\neg x,\neg z)$
and $\dual{\beta}(x)=\sim\beta(\neg x)$. Then:
\begin{enumerate}[(i)]
\item $\sim\theta'=\mu x.\dual{\alpha}(x,\at{i}\dual{\beta}(x))$, since
\[
\sim\bigl(\alpha(\neg x,\at{i}\beta(\neg x))\bigr)\ =\
\dual{\alpha}(x,\at{i}\sim\beta(\neg x))\ =\
\dual{\alpha}(x,\at{i}\dual{\beta}(x)).
\]
\item $\sim\theta'_\top=\mu x.\dual{\alpha}(x,\bot)$ and $\sim\theta'_\bot=\mu x.\dual{\alpha}(x,\top)$,
and $\at{i}\dual{\beta}(\sim\theta'_\top)=\at{i}\sim\beta(\theta'_\top)=\sim h$.
\item By Theorem~\ref{thm:sep-mu} for $\dual{\alpha}$ and $\dual{\beta}$,
$\vdash\sim\theta'\leftrightarrow\sim\theta'_\top\lor(\sim h\land\sim\theta'_\bot)$.
\item Applying $\sim$ to both sides by $(\mathrm{CT})$ gives the claim. \qedhere
\end{enumerate}
\end{proof}

\begin{remark}[The Beki\'c principle]\label{rem:bekic}
The first equivalence of Theorem~\ref{thm:sep-mu} has a simple reading. If we regard
$\at{i}\beta(x)$ as the value of a second variable $z$, then $\theta$ is the $x$-component of the
least solution of the system $x=\alpha(x,z)$, $z=\at{i}\beta(x)$. By the Beki\'c principle
\cite{Bekic84}, this solution can be computed by first solving $z=\at{i}\beta(\mu x.\alpha(x,z))$.
The right-hand side takes only the values $\emptyset$ and $W$, and a monotone map on
$\{\emptyset,W\}$ reaches its least fixpoint after one step, here at $\at{i}\beta(\theta_\bot)=g$.
Steps~2 and~3 of the proof carry out this argument inside $\Kozh$.
\end{remark}

\begin{definition}[Global subformulas, separated formulas]\label{def:separated}
A \emph{global subformula occurrence} of a formula is an occurrence of a subformula of the
form $\at{i}\psi$. A formula $\theta$ is \emph{separated} if for every global subformula
occurrence $\at{i}\psi$ in $\theta$ and every binder $\eta x$ of $\theta$ ($\eta\in\{\mu,\nu\}$)
whose scope contains that occurrence, $x\notin\Free(\psi)$.

Let $\delta$ be a formula and $x$ a variable. A global subformula occurrence in $\delta$ is
\emph{$x$-crossing} if $x$ occurs free in it, and \emph{maximal} (outermost) if no other global subformula
occurrence of $\delta$ contains it. We write $k(\delta,x)$ for the number of
distinct formulas that have a maximal $x$-crossing occurrence in $\delta$.
\end{definition}

For example, $\mu x.(\Diamond x\lor\at{i}p)$ is separated, but $\mu x.(\Diamond x\lor\at{i}x)$
is not: what matters is not whether $\at{i}$ lies under $\mu x$, but whether $x$ occurs free
inside it. For
\[
\delta\ =\ (\at{i}x\land\Diamond\at{i}x)\lor\at{j}(\at{\ell}x),
\]
we have $k(\delta,x)=2$. The formula $\at{i}x$ has two maximal $x$-crossing occurrences but is
counted once, and $\at{\ell}x$ is not maximal, since it lies inside $\at{j}(\at{\ell}x)$.

\begin{theorem}[Separated normal form]\label{thm:sep-nf}
For every formula $\theta$ there is a separated formula $\sep{\theta}$ such that
$\vdash\theta\leftrightarrow\sep{\theta}$ and $\Free(\sep{\theta})\subseteq\Free(\theta)$.
\end{theorem}
\begin{proof}
We first define $\sep{\theta}$ by recursion, and then show that it has the required properties.

\smallskip\noindent\emph{Construction.} By recursion on $\theta$. For a literal $\theta$, put
$\sep{\theta}:=\theta$. For the other cases except binders, put
\[
\sep{(\alpha\circ\beta)}:=\sep{\alpha}\circ\sep{\beta}\quad(\circ\in\{\lor,\land\}),
\qquad
\sep{(\triangle\alpha)}:=\triangle\,\sep{\alpha}\quad(\triangle\in\{\Diamond,\Box,\at{j}\}).
\]
For the binder case, we first define, for every separated formula $\delta$, a formula
$S(\eta x.\delta)$ by recursion on $k=k(\delta,x)$, and then put
\[
\sep{(\eta x.\delta)}\ :=\ S(\eta x.\sep{\delta}).
\]
This is well defined, since $\sep{\delta}$ is separated.

If $k=0$, put $S(\eta x.\delta):=\eta x.\delta$.

Let $k>0$. Choose a formula $\at{i}\beta(x)$ with a maximal $x$-crossing occurrence in
$\delta$, and let $\alpha(x,z)$ be the result of replacing every maximal occurrence of
$\at{i}\beta(x)$ in $\delta$ by a fresh variable $z$. Since negation is applied only to
literals, $z$ is positive in $\alpha$. Moreover, $\delta=\alpha(x,\at{i}\beta(x))$ with
capture-free substitution: if $\eta' y$ is a binder of $\delta$ whose scope contains a replaced
occurrence, then $y\notin\Free(\beta)$, since $\delta$ is separated. Put
$\theta_e:=\eta x.\alpha(x,e)$ for $e\in\{\bot,\top\}$, and
\[
S(\mu x.\delta)\ :=\ S(\theta_\bot)\lor(\at{i}\beta(S(\theta_\bot))\land S(\theta_\top)),
\qquad
S(\nu x.\delta)\ :=\ S(\theta_\top)\land(\at{i}\beta(S(\theta_\top))\lor S(\theta_\bot)).
\]
Here $S(\theta_\bot)$ and $S(\theta_\top)$ are given by the recursion for $k-1$; see
\emph{Termination} below. We fix an arbitrary choice of $\at{i}\beta(x)$ at each step; everything
below holds for every choice.

\smallskip\noindent\emph{Termination: the bodies $\alpha(x,\bot)$ and $\alpha(x,\top)$ are
separated, and $k(\alpha(x,e),x)=k-1$.} Separatedness is preserved, because replacing
subformula occurrences by constants removes global subformula occurrences and creates no new
ones. The replaced occurrences are maximal, so they are not inside other maximal $x$-crossing
occurrences. Hence the other $k-1$ formulas keep their maximal $x$-crossing occurrences, and no
new ones appear.

\smallskip\noindent\emph{Provable equivalence.} We follow the construction. In the structural
cases, Lemma~\ref{lem:basic}(3) gives the equivalence in both directions. In the binder case,
$\vdash\delta\leftrightarrow\sep{\delta}$ by the induction hypothesis, so
$\vdash\eta x.\delta\leftrightarrow\eta x.\sep{\delta}$ by Lemma~\ref{lem:repl-equiv} (the
variable $x$ may be free in $\delta$). For separated $\delta$ with $k>0$ and $\eta=\mu$,
Theorem~\ref{thm:sep-mu} gives
\[
\vdash\ \mu x.\delta\ \leftrightarrow\ \theta_\bot\lor(\at{i}\beta(\theta_\bot)\land\theta_\top).
\]
By the induction hypothesis for $k-1$, $\vdash\theta_e\leftrightarrow S(\theta_e)$, and by
Lemma~\ref{lem:basic}(3), $\vdash\at{i}\beta(\theta_\bot)\leftrightarrow\at{i}\beta(S(\theta_\bot))$.
Replacing these by Lemma~\ref{lem:basic}(3) gives $\vdash\mu x.\delta\leftrightarrow S(\mu x.\delta)$.
The case $\eta=\nu$ is the same, with Corollary~\ref{cor:sep-nu} in place of
Theorem~\ref{thm:sep-mu}.

\smallskip\noindent\emph{Separatedness and free variables.} In the structural cases no new binder
appears, so the result is separated. If $k=0$, then $\eta x.\delta$ is separated: the only new
binder is $\eta x$, and no global subformula occurrence of $\delta$ contains $x$ free.

Let $k>0$ and $\eta=\mu$; for $\eta=\nu$, read $\theta_\top$ for $\theta_\bot$ inside
$\at{i}\beta(\cdot)$. The formulas $S(\theta_\bot)$ and $S(\theta_\top)$ are separated.
In $\at{i}\beta(S(\theta_\bot))$ we check three kinds of global subformula occurrences.
\begin{itemize}
\item The outermost occurrence $\at{i}\beta(S(\theta_\bot))$ is under no binder.
\item An occurrence which comes from a global subformula occurrence $\at{j}\beta'$ of $\beta$,
with $S(\theta_\bot)$ substituted for $x$. Let $\eta' y$ be a binder of $\beta$ above it. Since
$\beta$ is a subformula of the separated formula $\delta$, $y\notin\Free(\beta')$. Also
$y\notin\Free(S(\theta_\bot))$, because $\Free(S(\theta_\bot))\subseteq\Free(\delta)\setminus\{x\}$ and $y$
is bound in $\delta$. So $y$ is not free in the substituted occurrence.
\item An occurrence inside a copy of $S(\theta_\bot)$. Binders inside $S(\theta_\bot)$ are harmless,
since $S(\theta_\bot)$ is separated. A binder $\eta' y$ of $\beta$ above the copy is harmless, since
$y\notin\Free(S(\theta_\bot))$ as above.
\end{itemize}
No step adds free variables.
\end{proof}

\begin{remark}[Size of the separated form]\label{rem:size}
The formula $\sep{\theta}$ may be much larger than $\theta$: each use of
Theorem~\ref{thm:sep-mu} copies the body of a binder three times, and nested binders multiply
this. We give no size bound; the size does not matter for completeness.
\end{remark}
\section{Splitting and locality}\label{sec:split-loc}
\subsection{Splitting modal steps}\label{sec:split}
In this subsection $I\subseteq\Nom$ is a fixed finite set of nominals. We put
\[
N:=\bigvee_{i\in I}i,\qquad \neg N:=\bigwedge_{i\in I}\neg i ,
\]
so $\sim N=\neg N$. If $I=\emptyset$, then $N=\bot$ and $\neg N=\top$.
\begin{lemma}\label{lem:dia-nominal}
For every $i\in\Nom$ and every formula $\sigma$:
$\vdash\Diamond(i\land\sigma)\leftrightarrow\Diamond i\land\at{i}\sigma$.
\end{lemma}
\begin{proof}
\emph{Left to right.} By Lemma~\ref{lem:basic}(3), $\vdash\Diamond(i\land\sigma)\to\Diamond i$.
By $(\mathrm{Intro})$, $\vdash i\land\sigma\to\at{i}\sigma$, hence
$\vdash\Diamond(i\land\sigma)\to\Diamond\at{i}\sigma$ by Lemma~\ref{lem:basic}(3), and
$\vdash\Diamond\at{i}\sigma\to\at{i}\sigma$ by $(\mathrm{Back})$.
\emph{Right to left.} By Lemma~\ref{lem:global}(3) for the global formula $\at{i}\sigma$,
$\vdash\at{i}\sigma\land\Diamond i\to\Diamond(\at{i}\sigma\land i)$. By $(\mathrm{Elim})$,
$\vdash i\land\at{i}\sigma\to\sigma$, hence $\vdash\at{i}\sigma\land i\to i\land\sigma$, and
Lemma~\ref{lem:basic}(3) gives $\vdash\Diamond(\at{i}\sigma\land i)\to\Diamond(i\land\sigma)$.
\end{proof}
\begin{remark}\label{rem:bridge}
The axiom $(\mathrm{Bridge})$ of \cite{Tamura13},
$\Diamond i\land\at{i}\sigma\to\Diamond\sigma$, follows from the right-to-left direction of
Lemma~\ref{lem:dia-nominal} and monotonicity.
\end{remark}
\begin{lemma}[Splitting]\label{lem:split}
For every formula $\sigma$:
\begin{enumerate}
\item $\vdash\Diamond\sigma\ \leftrightarrow\ \Diamond(\neg N\land\sigma)\ \lor\
\bigvee_{i\in I}(\Diamond i\land\at{i}\sigma)$.
\item $\vdash\Box\sigma\ \leftrightarrow\ \Box(N\lor\sigma)\ \land\
\bigwedge_{i\in I}(\Box\neg i\lor\at{i}\sigma)$.
\end{enumerate}
\end{lemma}
Intuitively, (1) splits the successors satisfying $\sigma$
into unnamed and named worlds. Dually, (2) requires $\sigma$
at every unnamed successor and at every named successor,
since $\Box\neg i\lor\at{i}\sigma$ is equivalent to
$\Diamond i\to\at{i}\sigma$, meaning that if the world named
$i$ is a successor, then $\sigma$ holds there.
\begin{proof}
(1) By $(\mathrm{CT})$,
$\vdash\sigma\leftrightarrow(\neg N\land\sigma)\lor\bigvee_{i\in I}(i\land\sigma)$. Since
$\Diamond$ distributes over finite disjunctions (by $(\mathrm{Nec})$ and $(\mathrm{K})$),
$\vdash\Diamond\sigma\leftrightarrow\Diamond(\neg N\land\sigma)\lor\bigvee_{i\in I}\Diamond(i\land\sigma)$.
Apply Lemma~\ref{lem:dia-nominal} to each disjunct.
(2) Apply (1) to $\sim\sigma$ and take the dual of both sides, using
$\sim\Diamond\sim\sigma=\Box\sigma$, $\sim\Diamond(\neg N\land\sim\sigma)=\Box(N\lor\sigma)$,
and $\sim(\Diamond i\land\at{i}\sim\sigma)=\Box\neg i\lor\at{i}\sigma$.
\end{proof}
\begin{definition}[$I$-split formulas, the translation $\tau$]\label{def:split}
A formula is \emph{$I$-split} if all its nominals belong to $I$ and each of its modal
subformulas (subformulas of the form $\Diamond\sigma$ or $\Box\sigma$) has one of the four shapes
\[
\Diamond(\neg N\land\sigma),\qquad \Diamond i,\qquad \Box(N\lor\sigma),\qquad \Box\neg i
\qquad(i\in I).
\]
The translation $\tau=\tau_I$ is defined by recursion: $\tau$ is the identity on literals,
commutes with $\lor$, $\land$, $\at{j}$, $\mu x$, and $\nu x$, and
\begin{align*}
\tau(\Diamond\sigma)&:=\Diamond(\neg N\land\tau(\sigma))\ \lor\
\bigvee_{i\in I}(\Diamond i\land\at{i}\tau(\sigma)),\\
\tau(\Box\sigma)&:=\Box(N\lor\tau(\sigma))\ \land\
\bigwedge_{i\in I}(\Box\neg i\lor\at{i}\tau(\sigma)).
\end{align*}
\end{definition}
\begin{lemma}\label{lem:tau}
Let $\theta$ be a formula all of whose nominals belong to $I$.
\begin{enumerate}
\item $\tau(\theta)$ is $I$-split, $\Free(\tau(\theta))=\Free(\theta)$, and every variable
that is positive in $\theta$ is positive in $\tau(\theta)$.
\item $\vdash\theta\leftrightarrow\tau(\theta)$.
\item Literals whose nominals belong to $I$ are $I$-split. If $\theta$ is $I$-split, then so are $\sim\theta$ and every subformula of
$\theta$, and so is every formula obtained from $\theta$ by (a) replacing occurrences of
variables or of global subformulas by $I$-split formulas, (b) prefixing a binder,
(c) combining with $I$-split formulas by $\lor$, $\land$, or $\at{j}$ with $j\in I$, or
(d) forming $\Diamond(\neg N\land\theta)$ or $\Box(N\lor\theta)$.
\item If $\theta$ is $I$-split, then the formula $\sep{\theta}$ given by the construction in the proof of
Theorem~\ref{thm:sep-nf} is $I$-split, for every choice made there.
\end{enumerate}
\end{lemma}
\begin{proof}
(1) By induction on $\theta$. The modal subformulas of $\tau(\Diamond\sigma)$ are
$\Diamond(\neg N\land\tau(\sigma))$, the formulas $\Diamond i$ ($i\in I$), and the modal
subformulas of $\tau(\sigma)$; the case $\Box\sigma$ is dual; the other clauses create no
modal subformula. New nominals come only from $N$ and the indices $i\in I$, so they are in $I$. No clause adds,
removes, or negates a variable.

(2) By induction on $\theta$, using Lemma~\ref{lem:split} for the modal cases and
Lemma~\ref{lem:repl-equiv} to replace $\sigma$ by $\tau(\sigma)$ inside contexts and under
binders (whose variables may occur free in $\sigma$).

(3) For $\sim$: $\sim\Diamond(\neg N\land\sigma)=\Box(N\lor\sim\sigma)$ and
$\sim\Diamond i=\Box\neg i$, and dually. For (a): in an $I$-split formula, the argument of a modal subformula is
$\neg N\land\sigma$, $i$, $N\lor\sigma$, or $\neg i$. It is neither a variable nor a global
subformula, and $\neg N$, $N$, $i$, $\neg i$ contain neither. So such a replacement happens
inside some $\sigma$, or outside all modal subformulas, and the four shapes are kept.
Subformulas: a modal subformula of a subformula of $\theta$ is a modal subformula of $\theta$.
(b) and (c): the modal subformulas of the result are those of its components. (d): the only
new modal subformula is the formula itself, which has an allowed shape; $\neg N$ and $N$
contain no modal subformula.

(4) By induction on $\theta$, along the construction in the proof of Theorem~\ref{thm:sep-nf}. By (3), the
induction hypothesis applies to all subformulas of $\theta$. For literals,
$\sep{\theta}=\theta$. In the structural cases, $\sep{\theta}$ is built from the separated
forms of the immediate subformulas by $\lor$, $\land$, $\at{j}$, $\Diamond$, or $\Box$. If
$\theta$ is modal, then (since $\theta$ is $I$-split) $\theta$ is $\Diamond(\neg N\land\sigma)$, $\Diamond i$,
$\Box(N\lor\sigma)$, or $\Box\neg i$, and its separated form is
$\Diamond(\neg N\land\sep{\sigma})$, $\Diamond i$, $\Box(N\lor\sep{\sigma})$, or $\Box\neg i$,
which is $I$-split by (3)(d). In the binder case, $\eta x.\sep{\delta}$ arises by prefixing a
binder; the bodies $\alpha(x,\bot)$ and $\alpha(x,\top)$ arise by replacing global
subformula occurrences by constants; $\theta_\bot,\theta_\top$ arise by prefixing binders; $\beta(S(\theta_e))$ ($e\in\{\bot,\top\}$)
arises from the subformula $\beta$ by replacing a variable; and the results are combined by
$\lor$, $\land$, and $\at{i}$. The formulas $S(\theta_\bot)$ and $S(\theta_\top)$ are $I$-split by the inner induction on $k$ in Theorem~\ref{thm:sep-nf}. All these operations are covered by (3).
\end{proof}

\subsection{A locality lemma}\label{sec:local}
Let $\LI$ be the modal $\mu$-calculus over the atomic symbols $\Prop\cup I$; that is, the
nominals in $I$ are read as ordinary propositional letters. An \emph{$\LI$-model} is a Kripke
model $(W,R,V)$ over $\Prop\cup I$; $V(i)$ ($i\in I$) may have any size. Formulas of the hybrid
$\mu$-calculus without satisfaction operators whose nominals are in $I$ are $\LI$-formulas; they
are interpreted in $\LI$-models by the clauses of Definition~\ref{def:semantics}. A world of an
$\LI$-model is \emph{named} if it satisfies $N$, and \emph{unnamed} otherwise.
\begin{definition}[$I$-bisimulation]\label{def:I-bisim}
Let $\mathcal{M}=(W,R,V)$ and $\mathcal{M}'=(W',R',V')$ be $\LI$-models. For $v\in W$, $v'\in W'$, and a relation
$Z\subseteq W\times W'$, write $v\approx_Z v'$ if either both $v$ and $v'$ are unnamed and
$(v,v')\in Z$, or both are named and satisfy the same nominals of $I$. A relation
$Z\subseteq W\times W'$ is an \emph{$I$-bisimulation} if for all $(w,w')\in Z$:
\begin{enumerate}[(B1)]
\item $w$ and $w'$ satisfy the same symbols of $\Prop\cup I$;
\item for every $v\in W$ with $wRv$ there is $v'\in W'$ with $w'R'v'$ and $v\approx_Z v'$;
\item for every $v'\in W'$ with $w'R'v'$ there is $v\in W$ with $wRv$ and $v\approx_Z v'$.
\end{enumerate}
\end{definition}
So an $I$-bisimulation does not need to continue after a named successor: it compares only
the nominals of $I$ true there. The next lemma is the core of the second half of our proof.
\begin{lemma}[Locality]\label{lem:local}
Let $Z$ be an $I$-bisimulation between $\LI$-models $\mathcal{M}$ and $\mathcal{M}'$, and let $\sigma$ be an
$I$-split $\LI$-formula. If $(w,w')\in Z$, then $\mathcal{M},w\models\sigma$ iff $\mathcal{M}',w'\models\sigma$.
\end{lemma}
\begin{proof}
Call a pair $(X,X')$ with $X\subseteq W$ and $X'\subseteq W'$ \emph{compatible} if
$w\in X\Leftrightarrow w'\in X'$ for all $(w,w')\in Z$. In the fixpoint cases the valuation
of the bound variable changes, so (B1) cannot be used directly. Only (B1) refers to the
valuation of $\Prop$; (B2) and (B3) refer only to $R$, $R'$ and to the nominals of $I$, on which
the valuations below agree with $V,V'$. So we prove the following more general statement by
induction on $\sigma$ (subformulas of $I$-split formulas are $I$-split,
Lemma~\ref{lem:tau}(3)):
\begin{quote}
If $U,U'$ are valuations on $W,W'$ that agree with $V,V'$ on $I$, and $(U(q),U'(q))$ is
compatible for every $q\in\Prop\cup I$, then $([\![\sigma]\!]_{U},[\![\sigma]\!]_{U'})$ is
compatible.
\end{quote}
Here $[\![\sigma]\!]_U$ is the denotation of $\sigma$ in $(W,R,U)$. The lemma is the case
$U=V$, $U'=V'$ (by (B1)). Let $(w,w')\in Z$.

\emph{Literals:} by the hypothesis on $U,U'$. \emph{Cases $\lor,\land$:} by the induction
hypothesis.

\emph{Case $\Diamond(\neg N\land\sigma)$.} Let $w$ satisfy it with witness $v$: $wRv$, $v$ is
unnamed, and $v\in[\![\sigma]\!]_U$. By (B2) there is $v'$ with $w'R'v'$ and $v\approx_Z v'$.
Since $v$ is unnamed, $v'$ is unnamed and $(v,v')\in Z$. By the induction hypothesis,
$v'\in[\![\sigma]\!]_{U'}$. So $w'$ satisfies the formula. The converse uses (B3).

\emph{Case $\Diamond i$.} Let $wRv$ with $v\in U(i)=V(i)$. By (B2) there is $v'$ with
$w'R'v'$ and $v\approx_Z v'$. Since $v$ is named, $v'$ is named and satisfies the same
nominals of $I$, so $v'\in V'(i)=U'(i)$. The converse uses (B3).

\emph{Case $\Box(N\lor\sigma)$.} Let $w$ satisfy it and let $w'R'v'$. By (B3) there is $v$
with $wRv$ and $v\approx_Z v'$. If $v'$ is named we are done. Otherwise $v$ is unnamed and
$(v,v')\in Z$; then $v\in[\![\sigma]\!]_U$, and $v'\in[\![\sigma]\!]_{U'}$ by the induction
hypothesis. The converse uses (B2).

\emph{Case $\Box\neg i$.} Dual to the case $\Diamond i$.

\emph{Case $\mu x.\delta$.} Let $X_\xi$ and $X'_\xi$ be the ordinal approximants of the least
fixpoints in the two models: $X_0=\emptyset$,
$X_{\xi+1}=[\![\delta]\!]_{U[x\mapsto X_\xi]}$, and $X_\lambda=\bigcup_{\xi<\lambda}X_\xi$ at
limit ordinals $\lambda$; similarly for $X'_\xi$. By induction on $\xi$, $(X_\xi,X'_\xi)$ is
compatible: for $\xi=0$ trivially, at successor ordinals by the induction hypothesis for
$\delta$ with the valuations $U[x\mapsto X_\xi]$ and $U'[x\mapsto X'_\xi]$, and at limit ordinals because unions of compatible pairs are compatible. Take $\xi$ so large that
both sequences are stable.

\emph{Case $\nu x.\delta$.} Dual, with approximants from above ($X_0=W$, $X'_0=W'$) and
intersections at limit ordinals.
\end{proof}
\section{Completeness}\label{sec:completeness}
\subsection{Eliminating satisfaction operators and encoding nominals}\label{sec:signs}
This subsection prepares the reduction of the completeness
problem for $\Kozh$ to the ordinary modal $\mu$-calculus.
The main task is to eliminate satisfaction operators $\at{i}$
and encode the information carried by nominals $i$ in a form
that can be handled by $\Koz$.

Specifically, we first fix the truth values of global subformulas
to eliminate satisfaction operators. To this end, we introduce
a formula $\Gamma_s$ expressing a guess of these truth values
and prove within $\Kozh$ that $\Gamma_s$ implies the equivalence
of $\theta$ and $\theta^s$, where $\theta^s$ contains no
satisfaction operators. We then encode which nominals name
the same world and what must hold at those worlds as formulas
of the ordinary modal $\mu$-calculus.

In this subsection $\theta$ is a separated formula whose nominals are all in the finite set $I$.
Let
\[
G:=\{\at{i}\psi\mid\at{i}\psi\in\Sub(\theta)\}\ \cup\ \{\at{i}j\mid i,j\in I\}.
\]
Fix an enumeration $g_1,\dots,g_m$ of $G$ such that each element of $G$ which is a proper
subformula of $g_k$ comes before $g_k$.
\begin{definition}[Sign assignments]\label{def:signs}
A \emph{sign assignment} is a map $s\colon G\to\{\top,\bot\}$. For a formula $\alpha$ all of
whose global subformulas belong to $G$, the formula $\alpha^s$ is obtained from $\alpha$ by
replacing every maximal global subformula occurrence $g$ by the constant $s(g)$. Thus
$\alpha^s$ contains no satisfaction operator. For $g=\at{i}\psi\in G$ put
\[
\widehat g:=\at{i}(\psi^s),\qquad
\widehat g^{\,s}:=\begin{cases}\widehat g=\at{i}(\psi^s)&\text{if }s(g)=\top,\\
\sim\widehat g=\at{i}(\sim\psi^s)&\text{if }s(g)=\bot,\end{cases}
\qquad
\Gamma_s:=\bigwedge_{k=1}^{m}\widehat{g_k}^{\,s}.
\]
\end{definition}
Here and below, $\sim\psi^s$ means $\sim(\psi^s)$.

$\Gamma_s$ is global. $\widehat{g_k}$ depends only on $s(g_1),\dots,s(g_{k-1})$. For
$g=\at{i}j$, $\widehat g=g$.
\begin{lemma}[Exhaustiveness]\label{lem:exhaustive}
$\vdash\bigvee_{s}\Gamma_s$, where $s$ ranges over all sign assignments.
\end{lemma}
\begin{proof}
For $0\le k\le m$ let $\Gamma_s^{\le k}:=\bigwedge_{l\le k}\widehat{g_l}^{\,s}$; it depends
only on $s{\restriction}\{g_1,\dots,g_k\}$. We show by induction on $k$ that the disjunction
of $\Gamma_s^{\le k}$ over all assignments to $g_1,\dots,g_k$ is a classical tautology. For
$k=0$ it is $\top$. For the step, $\widehat{g_{k+1}}$ depends only on the values on
$g_1,\dots,g_k$, so
\[
\bigvee_{s{\restriction}k+1}\Gamma_s^{\le k+1}
\ =\ \bigvee_{s{\restriction}k}\bigl(\Gamma_s^{\le k}\land(\widehat{g_{k+1}}\lor\sim\widehat{g_{k+1}})\bigr)
\]
up to propositional equivalence, and the claim follows from the induction hypothesis.
\end{proof}
\begin{lemma}[Evaluation under $\Gamma_s$]\label{lem:eval}
Let $s$ be a sign assignment.
\begin{enumerate}
\item For every $g=\at{i}\psi\in G$: $\vdash\Gamma_s\land\psi\to\psi^s$ and
$\vdash\Gamma_s\land\psi^s\to\psi$.
\item For every $g\in G$: $\vdash\Gamma_s\to g$ if $s(g)=\top$, and $\vdash\Gamma_s\to\sim g$
if $s(g)=\bot$.
\item $\vdash\Gamma_s\to(\theta\leftrightarrow\theta^s)$.
\end{enumerate}
\end{lemma}
\begin{proof}
We prove (1) and (2) for $g_k$ by induction on $k$.

(1) Let $g_k=\at{i}\psi$, and let $h_1,\dots,h_r$ be the distinct formulas with a maximal
global subformula occurrence in $\psi$. They are in $G$ and come before $g_k$. Let
$\psi_0(z_1,\dots,z_r)$ be obtained from $\psi$ by replacing the maximal occurrences of $h_l$ by
a fresh variable $z_l$. Then $\psi=\psi_0(h_1,\dots,h_r)$ and
$\psi^s=\psi_0(s(h_1),\dots,s(h_r))$. The substitution is capture-free: $\theta$ is separated,
so no binder of $\psi_0$ above $z_l$ binds a free variable of $h_l$. Also, by separatedness,
the free variables of the elements of $G$ (and so of $\Gamma_s$) are free variables of
$\theta$; so none of them is bound in $\psi_0$.
By the induction hypothesis (2), $\vdash\Gamma_s\land h_l\to s(h_l)$ and
$\vdash\Gamma_s\land s(h_l)\to h_l$ for each $l$. Lemma~\ref{lem:replace} for the context
$\psi_0$ and the global formula $\Gamma_s$ gives both parts of (1).

(2) By (1) and Lemma~\ref{lem:global}(5),
$\vdash\Gamma_s\land\at{i}\psi\to\at{i}\psi^s$ and
$\vdash\Gamma_s\land\at{i}\psi^s\to\at{i}\psi$. If $s(g_k)=\top$, then $\at{i}\psi^s$ is a
conjunct of $\Gamma_s$, so $\vdash\Gamma_s\to g_k$. If $s(g_k)=\bot$, then
$\at{i}\sim\psi^s=\sim\at{i}\psi^s$ is a conjunct of $\Gamma_s$, so
$\vdash\Gamma_s\land\at{i}\psi\to\bot$, that is, $\vdash\Gamma_s\to\sim g_k$.

(3) Same as (1), with $\theta$ instead of $\psi$.
\end{proof}

\begin{definition}[Classes and patterns]\label{def:classes}
Let $s$ be a sign assignment. Put $i\approx_s j$ iff $s(\at{i}j)=\top$, for $i,j\in I$. If
$\approx_s$ is an equivalence relation on $I$, its equivalence classes are called
\emph{$s$-classes}, and $[i]$ denotes the class of $i$. For an $s$-class $c$ put
\[
\pi_c:=\bigwedge_{i\in c}i\ \land\bigwedge_{j\in I\setminus c}\neg j,
\qquad
C:=\neg N\ \lor\bigvee_{c}\pi_c,
\]
\[
\Psi_c:=\bigwedge\{\psi^s\mid\at{j}\psi\in G,\ j\in c,\ s(\at{j}\psi)=\top\}\ \land\
\bigwedge\{\sim\psi^s\mid\at{j}\psi\in G,\ j\in c,\ s(\at{j}\psi)=\bot\}.
\]
\end{definition}
Intuitively, an $s$-class collects the nominals that name the same world
according to $s$. The formula $\pi_c$ says that exactly the nominals in $c$
are true, $C$ says that the current world is unnamed or matches one
$s$-class, and $\Psi_c$ collects what $s$ requires at the world named by $c$.
\begin{lemma}[Nominal bookkeeping]\label{lem:classes}
Let $s$ be a sign assignment such that $\Gamma_s$ is consistent (i.e., $\nvdash\sim\Gamma_s$). Then $\approx_s$ is an equivalence relation on $I$, and for every
$i\in I$ with class $c=[i]$:
\begin{enumerate}
\item $\vdash\Gamma_s\to\at{i}\pi_c$.
\item $\vdash\Gamma_s\land i\to\pi_c$.
\item $\vdash\Gamma_s\to C$.
\item $\vdash\Gamma_s\to\at{i}\Psi_c$.
\end{enumerate}
\end{lemma}
\begin{proof}
For $g=\at{i}j$ the conjunct $\widehat g^{\,s}$ of $\Gamma_s$ is $\at{i}j$ or $\at{i}\neg j$.
\emph{Reflexivity.} If $s(\at{i}i)=\bot$, then $\vdash\Gamma_s\to\at{i}\neg i$, that is,
$\vdash\Gamma_s\to\sim\at{i}i$, which with $(\mathrm{Ref})$ contradicts consistency.
\emph{Symmetry.} If $s(\at{i}j)=\top$ and $s(\at{j}i)=\bot$, then
$\vdash\Gamma_s\to\at{i}j\land\sim\at{j}i$, contradicting $(\mathrm{Sym})$.
\emph{Transitivity.} If $s(\at{i}j)=s(\at{j}k)=\top$ and $s(\at{i}k)=\bot$, then
$\vdash\Gamma_s\to\at{i}j\land\at{j}k\land\sim\at{i}k$, contradicting the instance
$\at{i}j\land\at{j}k\to\at{i}k$ of $(\mathrm{Nom})$.

(1) For $j\in c$ the formula $\at{i}j$ is a conjunct of $\Gamma_s$, and for
$j\in I\setminus c$ the formula $\at{i}\neg j$ is. Combine them by $(\mathrm{Nec}_@)$ and
$(\mathrm{K}_@)$.
(2) By (1) and the instance $i\land\at{i}\pi_c\to\pi_c$ of $(\mathrm{Elim})$.
(3) By (2), $\vdash\Gamma_s\land i\to\bigvee_{c}\pi_c$ for every $i\in I$, hence
$\vdash\Gamma_s\land N\to\bigvee_c\pi_c$. Now use the tautology $N\lor\neg N$.
(4) Let $\at{j}\psi\in G$ with $j\in c$, and let $\chi$ be $\psi^s$ or $\sim\psi^s$ according
to the sign. Then $\at{j}\chi$ is a conjunct of $\Gamma_s$, and so is $\at{i}j$, since
$i\approx_s j$. By $(\mathrm{Nom})$, $\vdash\at{i}j\land\at{j}\chi\to\at{i}\chi$. Combine the
conjuncts by $(\mathrm{Nec}_@)$ and $(\mathrm{K}_@)$.
\end{proof}

\subsection{Completeness of $\Kozh$}
For an $\LI$-formula $\Phi$ put $\bstar\Phi:=\nu x.(\Phi\land\Box x)$, with $x$ fresh. In any
$\LI$-model, $w\models\bstar\Phi$ iff $\Phi$ holds at every world reachable from $w$ in
finitely many (possibly zero) $R$-steps.
\begin{lemma}\label{lem:bstar}
If $g$ is a global formula and $\vdash g\to\Phi$, then $\vdash g\to\bstar\Phi$.
\end{lemma}
\begin{proof}
By Lemma~\ref{lem:global}(1), $\vdash g\to\Phi\land\Box g$. Apply Lemma~\ref{lem:basic}(2)
with $\psi:=g$ and the context $\Phi\land\Box x$.
\end{proof}
\begin{lemma}[From $\Koz$ to $\Kozh$]\label{lem:koz-in-kozh}
If $\alpha$ is an $\LI$-formula and $\vdash_{\Koz}\alpha$, where the nominals of $I$ are read
as propositional letters, then $\vdash\alpha$.
\end{lemma}
\begin{proof}
Choose distinct variables $p_i\in\Prop$ ($i\in I$) not occurring in $\alpha$ or in a given
$\Koz$-derivation of $\alpha$, and let $\alpha'$ be the result of replacing each $i\in I$ by $p_i$
(and $\neg i$ by $\neg p_i$). Applying this replacement to the whole derivation gives a
$\Koz$-derivation of $\alpha'$ over $\Prop$; here we may assume that the derivation uses the symbols
of $I$ only as free letters, renaming bound variables if necessary. Every axiom scheme and rule of
$\Koz$ is one of $\Kozh$, so $\vdash\alpha'$. By Lemma~\ref{lem:subst} with
$\sigma:=\{p_i\mapsto i\mid i\in I\}$, $\vdash\alpha'\sigma$, and $\alpha'\sigma=\alpha$.
\end{proof}

\begin{theorem}[Completeness of $\Kozh$]\label{thm:hybrid-completeness}
Every $\Kozh$-consistent formula of the hybrid $\mu$-calculus is satisfiable in a hybrid
Kripke model. Consequently, $\models\theta$ implies $\vdash\theta$.
\end{theorem}
\begin{proof}
Let $\theta_0$ be consistent: $\nvdash\sim\theta_0$. Let $I$ be the finite set of nominals
occurring in $\theta_0$.

We first outline the argument. A sign assignment fixes the values of all
satisfaction subformulas. It remains to find ordinary models for finitely many
pieces: for each $s$-class, one whose root is named by its nominals and, if needed, one with an
unnamed root. The conjunct $\bstar C$ ensures that every named world in these models
matches an $s$-class, so that edges into it can be redirected to the root of that class.

\medskip\noindent\textbf{Step 1: normal form.} Put $\theta:=\sep{(\tau_I(\theta_0))}$. By
Lemma~\ref{lem:tau} and Theorem~\ref{thm:sep-nf}, $\theta$ is separated and $I$-split, and
$\vdash\theta_0\leftrightarrow\theta$. In particular $\theta$ is consistent. We use the
notation of Section~\ref{sec:signs} for this $\theta$.

\medskip\noindent\textbf{Step 2: a sign assignment.} By Lemma~\ref{lem:exhaustive} there is a
sign assignment $s$ such that $\Gamma_s\land\theta$ is consistent. By Lemma~\ref{lem:eval}(3),
$\Gamma_s\land\theta^s$ is consistent. In particular $\Gamma_s$ is consistent, so
Lemma~\ref{lem:classes} applies.

\medskip\noindent\textbf{Step 3: the root.} By Lemma~\ref{lem:classes}(3),
$\vdash\Gamma_s\to C$. Hence one of the following holds:
\begin{itemize}
\item[(A)] $\Gamma_s\land\theta^s\land\neg N$ is consistent (the root is unnamed);
\item[(B)] $\Gamma_s\land\theta^s\land\pi_{c_0}$ is consistent for some $s$-class $c_0$
(the root is the world named by $c_0$).
\end{itemize}
In case (B) choose $i_0\in c_0$. Since $\vdash\pi_{c_0}\to i_0$ and
$\vdash i_0\land\theta^s\to\at{i_0}\theta^s$ by $(\mathrm{Intro})$, the global formula
$\Gamma_s\land\at{i_0}\theta^s$ is consistent. Define
\[
\Gamma:=\begin{cases}\Gamma_s&\text{in case (A)},\\
\Gamma_s\land\at{i_0}\theta^s&\text{in case (B)},\end{cases}
\qquad
\rho_c:=\begin{cases}\pi_c\land\Psi_c\land\theta^s&\text{in case (B), if }c=c_0,\\
\pi_c\land\Psi_c&\text{otherwise},\end{cases}
\]
for every $s$-class $c$. Then $\Gamma$ is global and consistent, $\vdash\Gamma\to\Gamma_s$,
and
\begin{equation}\label{eq:gamma-rho}
\vdash\Gamma\to\at{i}\rho_{[i]}\qquad\text{for every }i\in I .
\end{equation}
Indeed, $\vdash\Gamma_s\to\at{i}\pi_{[i]}\land\at{i}\Psi_{[i]}$ by
Lemma~\ref{lem:classes}(1),(4). In case (B), for $i\in c_0$, the formula $\at{i}i_0$ is a
conjunct of $\Gamma_s$, and $\vdash\at{i}i_0\land\at{i_0}\theta^s\to\at{i}\theta^s$ by
$(\mathrm{Nom})$. Combine by $(\mathrm{Nec}_@)$ and $(\mathrm{K}_@)$.

All formulas $\rho_c$, $\theta^s$, $\neg N$, and $C$ are $I$-split $\LI$-formulas: $\theta$
is $I$-split, the operation $(\cdot)^s$ replaces global subformulas by constants, and
Lemma~\ref{lem:tau}(3) applies.

\medskip\noindent\textbf{Step 4: consistency in $\Koz$.} By Lemma~\ref{lem:classes}(3) and
Lemma~\ref{lem:bstar},
\begin{equation}\label{eq:gamma-bstar}
\vdash\Gamma\to\bstar C .
\end{equation}

\emph{Claim~1. For every $s$-class $c$, the $\LI$-formula $\rho_c\land\bstar C$ is
$\Koz$-consistent.} Suppose not: $\vdash_{\Koz}\rho_c\land\bstar C\to\bot$. By
Lemma~\ref{lem:koz-in-kozh} this is derivable in $\Kozh$. Choose $i\in c$. By
$(\mathrm{Nec}_@)$ and $(\mathrm{K}_@)$,
$\vdash\at{i}\rho_c\land\at{i}\bstar C\to\at{i}\bot$. By \eqref{eq:gamma-rho},
$\vdash\Gamma\to\at{i}\rho_c$. By \eqref{eq:gamma-bstar} and Lemma~\ref{lem:global}(5) (with
$\alpha:=\top$), together with $\vdash\at{i}\top$, we get $\vdash\Gamma\to\at{i}\bstar C$.
Finally $\vdash\sim\at{i}\bot$, since $\sim\at{i}\bot=\at{i}\top$ is derivable from
$\vdash\top$ by $(\mathrm{Nec}_@)$. Hence $\vdash\Gamma\to\bot$, contradicting the
consistency of $\Gamma$.

\emph{Claim~2. In case (A), the $\LI$-formula $\theta^s\land\neg N\land\bstar C$ is
$\Koz$-consistent.} Otherwise $\vdash\theta^s\land\neg N\land\bstar C\to\bot$ by
Lemma~\ref{lem:koz-in-kozh}, and with \eqref{eq:gamma-bstar} we get
$\vdash\Gamma_s\land\theta^s\land\neg N\to\bot$, contradicting (A).

\medskip\noindent\textbf{Step 5: models for the pieces.} By Theorem~\ref{thm:base}, applied
to $\LI$-formulas, every $\Koz$-consistent $\LI$-formula is satisfiable in an $\LI$-model. So,
for every $s$-class $c$, there is a pointed $\LI$-model $(\mathcal{M}_c,r_c)$ with
$\mathcal{M}_c,r_c\models\rho_c\land\bstar C$, and in case (A) a pointed $\LI$-model $(\mathcal{M}_0,r_0)$ with
$\mathcal{M}_0,r_0\models\theta^s\land\neg N\land\bstar C$. We replace each model by its submodel
generated by the root; so every world is reachable from the root. Let
$\mathfrak M=(W^{\mathfrak M},R^{\mathfrak M},V^{\mathfrak M})$ be the disjoint union of
these models. Truth of $\LI$-formulas is preserved under generated submodels and disjoint
unions. Hence, in $\mathfrak M$:
\begin{enumerate}[(M1)]
\item every world satisfies $C$; so every named world $w$ satisfies $\pi_{c(w)}$ for a unique
$s$-class $c(w)$;
\item $r_c\models\rho_c$ for every $s$-class $c$; in particular $c(r_c)=c$;
\item in case (A), $r_0\models\theta^s$ and $r_0$ is unnamed.
\end{enumerate}

\medskip\noindent\textbf{Step 6: redirecting edges.} Define
$e\colon W^{\mathfrak M}\to W^{\mathfrak M}$ by $e(w):=w$ if $w$ is unnamed and
$e(w):=r_{c(w)}$ if $w$ is named. Define $\mathfrak F=(W^{\mathfrak F},R^{\mathfrak F},V^{\mathfrak F})$ (Figure~\ref{fig:redirect}) by
\begin{align*}
W^{\mathfrak F}&:=\{w\in W^{\mathfrak M}\mid w\text{ unnamed}\}\ \cup\
\{r_c\mid c\text{ an $s$-class}\},\\
R^{\mathfrak F}&:=\{(u,e(v))\mid u\in W^{\mathfrak F},\ (u,v)\in R^{\mathfrak M}\},\\
V^{\mathfrak F}(q)&:=V^{\mathfrak M}(q)\cap W^{\mathfrak F}\qquad(q\in\Prop\cup I).
\end{align*}
$W^{\mathfrak F}$ is non-empty: if $I\neq\emptyset$, there is an $s$-class; if $I=\emptyset$,
then $\neg N=\top$, so case (A) holds and $r_0\in W^{\mathfrak F}$. The named worlds of
$\mathfrak F$ are exactly the roots $r_c$, and $r_c$ satisfies exactly the nominals in $c$
(by (M2)). Hence $V^{\mathfrak F}(i)=\{r_{[i]}\}$ for every $i\in I$. We extend
$V^{\mathfrak F}$ to $\Nom\setminus I$ by sending each $j\in\Nom\setminus I$ to an arbitrary
singleton subset of $W^{\mathfrak F}$. Then $\mathfrak F$ is a hybrid Kripke model. For formulas
without satisfaction operators whose nominals are in $I$, truth in $\mathfrak F$ as a hybrid
Kripke model is the same as truth in $\mathfrak F$ as an $\LI$-model.

\emph{Claim~3. The identity relation $Z:=\{(u,u)\mid u\in W^{\mathfrak F}\}$ is an
$I$-bisimulation between the $\LI$-models $\mathfrak F$ and $\mathfrak M$.} (B1) holds by the
definition of $V^{\mathfrak F}$. For (B2), let $(u,u')\in R^{\mathfrak F}$. Then $u'=e(v)$
for some $v$ with $(u,v)\in R^{\mathfrak M}$. If $v$ is unnamed, then $u'=v$ and
$(v,v)\in Z$. If $v$ is named, then $u'=r_{c(v)}$ is named and satisfies exactly the nominals
in $c(v)$, as does $v$ by (M1). In both cases $u'\approx_Z v$. For (B3), let
$(u,v)\in R^{\mathfrak M}$ with $u\in W^{\mathfrak F}$. Then $(u,e(v))\in R^{\mathfrak F}$
and $e(v)\approx_Z v$ by the same case distinction.

\begin{figure}[t]
\centering
\includegraphics[width=0.9\textwidth]{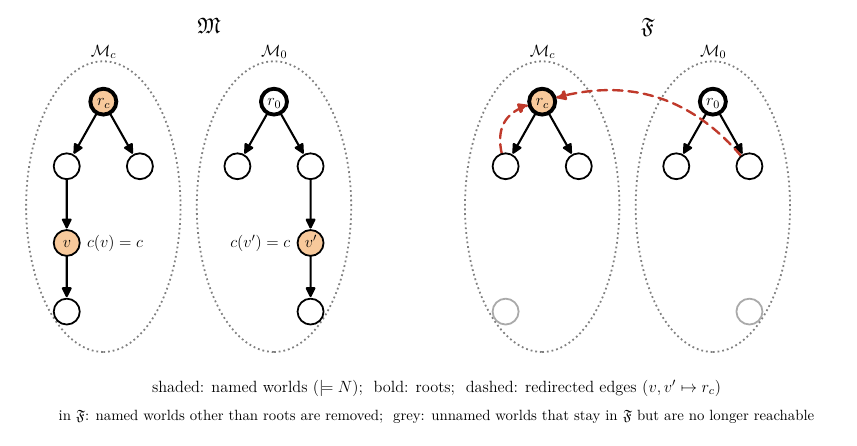}
\caption{Step 6. Left: the disjoint union $\mathfrak M$; several worlds may satisfy $\pi_c$.
Right: in $\mathfrak F$ every edge into a named world $v$ is redirected to the root $r_{c(v)}$,
and the named worlds other than the roots are removed. Grey worlds are unnamed; they stay in
$\mathfrak F$ but are no longer reachable from the roots. The identity on $W^{\mathfrak F}$ is an
$I$-bisimulation (Claim~3), because $I$-split formulas see a named successor only through the
nominals true there.}
\label{fig:redirect}
\end{figure}

\medskip\noindent\textbf{Step 7: truth in $\mathfrak F$.} By Claim~3 and
Lemma~\ref{lem:local}, every $I$-split $\LI$-formula has the same truth value at $u$ in
$\mathfrak F$ and in $\mathfrak M$, for every $u\in W^{\mathfrak F}$. Hence, by (M2) and (M3):
\begin{enumerate}[(F1)]
\item $\mathfrak F,r_c\models\rho_c$ for every $s$-class $c$;
\item $\mathfrak F,w_0\models\theta^s$, where $w_0:=r_0$ in case (A) and $w_0:=r_{c_0}$ in
case (B).
\end{enumerate}
We show that $\Gamma_s$ is true at every world of $\mathfrak F$. Let $g=\at{i}\psi\in G$. If
$s(g)=\top$, then $\psi^s$ is a conjunct of $\Psi_{[i]}$, hence true at $r_{[i]}$ by (F1),
and $r_{[i]}$ is the unique world named $i$; so $\widehat g=\at{i}\psi^s$ is true everywhere
in $\mathfrak F$. If $s(g)=\bot$, then $\sim\psi^s$ is a conjunct of $\Psi_{[i]}$, and
$\sim\widehat g$ is true everywhere in $\mathfrak F$.

By Lemma~\ref{lem:eval}(3) and soundness (Lemma~\ref{lem:soundness}),
$\Gamma_s\to(\theta\leftrightarrow\theta^s)$ is valid. With (F2) we get
$\mathfrak F,w_0\models\theta$. By soundness again, $\mathfrak F,w_0\models\theta_0$.

\medskip
Consequently, if $\nvdash\theta$, then $\sim\theta$ is consistent, hence satisfiable, so $\not\models\theta$.
\end{proof}

\begin{remark}[Quasi-forest shape]\label{rem:quasi-forest}
The proof does not need the pieces $(\mathcal{M}_c,r_c)$ and $(\mathcal{M}_0,r_0)$ to be trees. If we take their
tree unravellings from the roots in Step~5 (truth of $\LI$-formulas is invariant under
bisimulation), then, after deleting the worlds that are not reachable from the roots, the
model $\mathfrak F$ becomes a forest once the edges entering the roots $r_c$ are deleted; that
is, $\mathfrak F$ is a directed quasi-forest structure in the sense of \cite{BLMV08}, with the
nominals at the roots.
\end{remark}

\begin{corollary}\label{cor:admissible}
The rules $(\mu)$, $(\mathrm{NAME})$, $(\mathrm{PASTE})$, and $(\mathrm{EQUAL})$ of
\cite{Tamura13} are admissible in $\Kozh$.
\end{corollary}
\begin{proof}
These rules preserve validity over hybrid Kripke models (\cite[Theorem~6.1]{Tamura13}; for rules
with fresh nominals see also \cite{BtC06}), and $\Kozh$ proves every valid formula by
Theorem~\ref{thm:hybrid-completeness}.
\end{proof}

\subsection{An example: why splitting comes first}\label{sec:example}
We trace the proof of Theorem~\ref{thm:hybrid-completeness} on
\[
\theta_0\ :=\ \mu x.(p\lor\Diamond x\lor\at{i}x).
\]
Semantically, $\theta_0$ holds at $w$ iff $p$ is reachable from $w$, or $p$ is reachable from
the world named $i$. The binder $\mu x$ binds $x$ inside $\at{i}x$, so $\theta_0$ is not
separated.

\paragraph{Splitting.} Here $I=\{i\}$ and $N=i$. Since $\tau$ commutes with $\mu$, $\lor$, and
$\at{i}$,
\[
\tau(\theta_0)\ =\ \mu x.\bigl(p\lor\Diamond(\neg i\land x)\lor(\Diamond i\land\at{i}x)\lor
\at{i}x\bigr).
\]
The new disjunct $\Diamond i\land\at{i}x$ is the only way to look through an edge into the
$i$-world, and it looks there only through the global formula $\at{i}x$.

\paragraph{Separation.} In the body, only $\at{i}x$ has maximal $x$-crossing occurrences (two
of them). Replacing both by $z$, we get
$\alpha(x,z)=p\lor\Diamond(\neg i\land x)\lor(\Diamond i\land z)\lor z$ and $\beta(x)=x$.
Theorem~\ref{thm:sep-mu} gives
\[
\vdash\ \tau(\theta_0)\ \leftrightarrow\ \theta_\bot\lor(\at{i}\theta_\bot\land\theta_\top),
\]
where, after propositional simplification inside the binders (Lemma~\ref{lem:repl-equiv}),
\[
\theta_\bot\ =\ \mu x.\bigl(p\lor\Diamond(\neg i\land x)\bigr),\qquad
\theta_\top\ =\ \mu x.\bigl(p\lor\Diamond(\neg i\land x)\lor\Diamond i\lor\top\bigr).
\]
So $\theta_\bot$ says: $p$ is reachable along a path whose worlds after the first are unnamed. And
$\vdash\theta_\top$ by $(\mathrm{Prefix})$. The result $\theta:=\theta_\bot\lor(\at{i}\theta_\bot\land\theta_\top)$ is separated
and $I$-split. It says: $p$ is reachable without passing the $i$-world, or the $i$-world has
this property. This matches the semantic reading of $\theta_0$, because a shortest path to $p$
visits the $i$-world at most once.

\paragraph{Signs.} $G=\{\at{i}i,\ \at{i}\theta_\bot\}$. Every consistent $\Gamma_s$ has
$s(\at{i}i)=\top$ (by $(\mathrm{Ref})$), and there is one $s$-class $c=\{i\}$ with
$\pi_c=i$. For $\at{i}\theta_\bot$ there are two choices.
\begin{itemize}
\item $s(\at{i}\theta_\bot)=\top$: $\Gamma_s=\at{i}i\land\at{i}\theta_\bot$, $\theta^s=\theta_\bot\lor(\top\land
\theta_\top)$, and $\Psi_c=i\land\theta_\bot$. The $i$-world must reach $p$ via unnamed worlds; then $\theta^s$ holds everywhere.
\item $s(\at{i}\theta_\bot)=\bot$: $\Gamma_s=\at{i}i\land\at{i}\sim\theta_\bot$, $\theta^s=\theta_\bot\lor(\bot\land
\theta_\top)$, and $\Psi_c=i\land\sim\theta_\bot$. The root itself must reach $p$ via unnamed worlds.
\end{itemize}
We take the second choice and case (A) of Step~3. The two pieces are
$\rho_c\land\bstar C$ with $\rho_c=i\land\Psi_c$, and $\theta_\bot\land\neg i\land\bstar C$ for the
unnamed root. Both are $\Koz$-consistent, and Theorem~\ref{thm:base} gives models $(\mathcal{M}_c,r_c)$
and $(\mathcal{M}_0,r_0)$, where $i$ is an ordinary propositional letter.

\begin{figure}[t]
\centering
\includegraphics[width=0.9\textwidth]{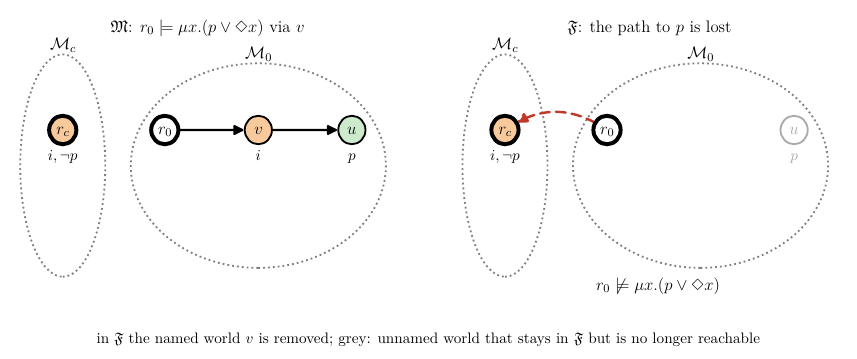}
\caption{Separation without splitting fails. Left: a $\Koz$-model of the root piece; the
witness for $\mu x.(p\lor\Diamond x)$ passes through a copy $v$ of the $i$-world. Right: the
edge into $v$ is redirected to $r_c$ and $v$ is removed; the unnamed world $u$ (grey) stays but
is no longer reachable, so the witness is lost. With splitting, the root piece is
$\mu x.(p\lor\Diamond(\neg i\land x))\land\neg i\land\bstar C$; this model does not satisfy it,
and every model of it keeps its witness after redirection.}
\label{fig:example}
\end{figure}

\paragraph{Why splitting comes first.} Suppose we separate $\theta_0$ directly. Then
$\theta_\bot=\mu x.(p\lor\Diamond x)$, and with the sign $\bot$ the root piece only requires
$\mu x.(p\lor\Diamond x)\land\neg i$. Theorem~\ref{thm:base} may give the model $\mathcal{M}_0$ on the left
of Figure~\ref{fig:example}: the root reaches $p$ only through a world $v$ with $i$. $\Koz$ does
not force $v$ to agree with $r_c$ except for the letter $i$, because $\Psi_c$ is required only at
the root $r_c$. If we redirect the edge into $v$ to $r_c$, which does not reach $p$, the witness
is lost. After splitting, this does not happen: $\theta_\bot$ follows only edges into unnamed worlds,
and redirection does not touch them. Edges into named worlds are seen only through $\Diamond i$
and the global formula $\at{i}x$; its value is fixed by $s$ and is guaranteed at $r_c$ by
$\Psi_c$. This is what Lemma~\ref{lem:local} says.

\section{The universal modality}\label{sec:universal}
Section~\ref{sec:separation} uses nothing about satisfaction operators
except Lemma~\ref{lem:global}. So the results of Section~\ref{sec:separation} carry over without change to the modal $\mu$-calculus with the
universal modality \cite{GP92}. The model construction is even simpler, since no worlds need to
be identified.

\paragraph{Language, semantics, and deductive system.}
Extend the positive normal form grammar of the modal $\mu$-calculus (over $\Prop$, without
nominals and satisfaction operators) by $\all\varphi$ and $\some\varphi$, with De Morgan duals
$\sim\all\varphi:=\some\sim\varphi$ and $\sim\some\varphi:=\all\sim\varphi$. In a Kripke model
$\mathcal{M}=(W,R,V)$ over $\Prop$, they are interpreted globally:
\[
[\![\all\alpha]\!]_V := \begin{cases} W & \text{if }[\![\alpha]\!]_V=W,\\
\emptyset & \text{otherwise},\end{cases}
\qquad
[\![\some\alpha]\!]_V := \begin{cases} W & \text{if }[\![\alpha]\!]_V\neq\emptyset,\\
\emptyset & \text{otherwise}.\end{cases}
\]
The Hilbert-style system $\Kozu$ is $\Koz$ (over the extended language) plus the axiom
schemes
\begin{align*}
&(\mathrm{K}_\forall)\ \ \vdash\ \all(\varphi\to\psi)\to(\all\varphi\to\all\psi) &
&(\mathrm{T})\ \ \vdash\ \all\varphi\to\varphi\\
&(4_\forall)\ \ \vdash\ \all\varphi\to\all\all\varphi &
&(5_\forall)\ \ \vdash\ \some\varphi\to\all\some\varphi\\
&(\mathrm{Incl})\ \ \vdash\ \all\varphi\to\Box\varphi
\end{align*}
and the rule
\[
(\mathrm{Nec}_\forall)\ \ \frac{\vdash\varphi}{\vdash\all\varphi}.
\]
Soundness of
$\Kozu$ for Kripke models over $\Prop$ is shown as in Lemma~\ref{lem:soundness}. In this section
$\vdash$ means derivability in $\Kozu$. A \emph{global formula} is now a finite conjunction of
formulas $\all\chi$ and $\some\chi$, and $O$ ranges over $\{\all,\some\}$.
\begin{lemma}\label{lem:global-u}
Let $g$ be a global formula of $\Kozu$. For all formulas $\alpha,\beta,\delta$ and
$O\in\{\all,\some\}$:
\begin{enumerate}
\item $\vdash g\to\Box g$.
\item $\vdash g\to\all g$.
\item $\vdash g\land\Diamond\delta\to\Diamond(g\land\delta)$ and
$\vdash g\land\Box\delta\to\Box(g\land\delta)$.
\item $\vdash g\land O\delta\to O(g\land\delta)$.
\item If $\vdash g\land\alpha\to\beta$, then $\vdash g\land O\alpha\to O\beta$.
\end{enumerate}
\end{lemma}
\begin{proof}
(2) For $g=\all\chi$ by $(4_\forall)$, and for $g=\some\chi$ by $(5_\forall)$; for conjunctions use that
$\all$ distributes over $\land$ by $(\mathrm{CT})$, $(\mathrm{Nec}_\forall)$, and
$(\mathrm{K}_\forall)$. (1) By (2) and $(\mathrm{Incl})$. (3) As in Lemma~\ref{lem:global}(3).
(5) From $\vdash g\to(\alpha\to\beta)$ we obtain
$\vdash\all g\to(\all\alpha\to\all\beta)$ directly by $(\mathrm{Nec}_\forall)$ and
$(\mathrm{K}_\forall)$, and $\vdash\all g\to(\some\alpha\to\some\beta)$ by applying
$(\mathrm{Nec}_\forall)$ and $(\mathrm{K}_\forall)$ to the contrapositive
$g\to(\sim\beta\to\sim\alpha)$ and contraposing the consequent; combine both with (2).
(4) is the instance of (5) with $\alpha:=\delta$ and $\beta:=g\land\delta$.
\end{proof}

\begin{proposition}\label{prop:transfer-u}
Lemmas~\ref{lem:basic}, \ref{lem:subst}, \ref{lem:repl-equiv}, \ref{lem:push},
and~\ref{lem:replace}, Theorem~\ref{thm:sep-mu}, Corollary~\ref{cor:sep-nu}, and
Theorem~\ref{thm:sep-nf} hold for $\Kozu$, with $O$ ($O\in\{\all,\some\}$) in place of $\at{i}$ and Lemma~\ref{lem:global-u} in place of Lemma~\ref{lem:global}. In
Corollary~\ref{cor:sep-nu}, the operator $O$ is replaced by its dual ($\some$ for $\all$, and
$\all$ for $\some$) in the auxiliary formula $\sim\theta'$.
\end{proposition}
\begin{proof}
The proofs are the same. In Lemmas~\ref{lem:basic}(3) and~\ref{lem:repl-equiv}, the new case for $O$ uses monotonicity of $O(\cdot)$: for $\all$ apply $(\mathrm{Nec}_\forall)$ and
$(\mathrm{K}_\forall)$ to the induction hypothesis, and for $\some$ apply them to the
contrapositive and contrapose again. In Lemma~\ref{lem:subst}, instances of the new axiom
schemes are mapped to instances of the same schemes, and $(\mathrm{Nec}_\forall)$ commutes with
substitution. The other properties of $\at{i}$ used in
Sections~\ref{sec:derived} and~\ref{sec:separation} are closure of single-operator global
formulas under $\sim$ and (1)--(5) of Lemma~\ref{lem:global-u}.
\end{proof}

\begin{theorem}[Completeness of $\Kozu$]\label{thm:universal-completeness}
Every $\Kozu$-consistent formula is satisfiable in a Kripke model in which $\all$ is
interpreted as truth at all worlds. Consequently, every valid formula of the modal
$\mu$-calculus with the universal modality is derivable in $\Kozu$.
\end{theorem}
\begin{proof}
Let $\theta_0$ be $\Kozu$-consistent, and let $\theta:=\sep{\theta_0}$
(Proposition~\ref{prop:transfer-u}). Let $G:=\{O\psi\in\Sub(\theta)\mid O\in\{\all,\some\}\}$,
enumerated so that proper subformulas come first (as in Section~\ref{sec:signs}). Define sign
assignments $s\colon G\to\{\top,\bot\}$, the $\Koz$-formulas $\alpha^s$, $\widehat g:=O(\psi^s)$
for $g=O\psi\in G$, and $\Gamma_s$ as in Definition~\ref{def:signs}.
Lemmas~\ref{lem:exhaustive} and~\ref{lem:eval} hold with the same proofs, using
Lemma~\ref{lem:global-u}(5). So there is a sign assignment $s$ such that $\Gamma_s\land\theta^s$
is consistent, and $\vdash\Gamma_s\to(\theta\leftrightarrow\theta^s)$.

Each conjunct of $\Gamma_s$ is $\all\chi$ or $\some\chi$, where $\chi$ is a formula of the
modal $\mu$-calculus. Let $P$ be the set of $\chi$ such that $\all\chi$ is a conjunct of
$\Gamma_s$, let $Q$ be the set of $\chi$ such that $\some\chi$ is a conjunct of $\Gamma_s$, and
put $\Phi:=\bigwedge P$. Then $\vdash\Gamma_s\to\all\Phi$.

\emph{Claim~1.} $\vdash\all\Phi\to\bstar\Phi$. By $(\mathrm{T})$ and
Lemma~\ref{lem:global-u}(1), $\vdash\all\Phi\to\Phi\land\Box\all\Phi$; apply
Lemma~\ref{lem:basic}(2) (for $\Kozu$).

\emph{Claim~2.} $\theta^s\land\bstar\Phi$ is $\Koz$-consistent. Otherwise
$\vdash\theta^s\land\bstar\Phi\to\bot$ (since a $\Koz$-derivation is a
$\Kozu$-derivation). With Claim~1 we get $\vdash\Gamma_s\land\theta^s\to\bot$, a
contradiction.

\emph{Claim~3.} For every $\chi\in Q$, $\chi\land\bstar\Phi$ is $\Koz$-consistent. Otherwise
$\vdash\bstar\Phi\to\sim\chi$, hence $\vdash\all\bstar\Phi\to\all\sim\chi$ by
$(\mathrm{Nec}_\forall)$ and $(\mathrm{K}_\forall)$. By $(4_\forall)$ and Claim~1,
$\vdash\all\Phi\to\all\bstar\Phi$. Thus $\vdash\Gamma_s\to\all\sim\chi$, that is,
$\vdash\Gamma_s\to\sim\some\chi$. Since $\some\chi$ is also a conjunct of $\Gamma_s$, we get
$\vdash\sim\Gamma_s$, contradicting the consistency of $\Gamma_s$.

By Theorem~\ref{thm:base} there are pointed Kripke models $(\mathcal{M}_\theta,r_\theta)$ of
$\theta^s\land\bstar\Phi$ and $(\mathcal{M}_\chi,r_\chi)$ of $\chi\land\bstar\Phi$ for each $\chi\in Q$,
each generated by its root. Let $\mathfrak U$ be their disjoint union, with $\all$ and $\some$
interpreted over all worlds of $\mathfrak U$. Truth of formulas of the modal $\mu$-calculus is
preserved under generated submodels and disjoint unions. Every world of $\mathfrak U$ satisfies
$\Phi$, so $\all\chi$ holds everywhere in $\mathfrak U$ for $\chi\in P$; and $\some\chi$ holds
everywhere in $\mathfrak U$ for $\chi\in Q$, with witness $r_\chi$. Hence $\Gamma_s$ holds at
every world of $\mathfrak U$. By soundness of $\Kozu$, $\Gamma_s\to(\theta\leftrightarrow\theta^s)$
holds at $r_\theta$, and $\mathfrak U,r_\theta\models\theta^s$. So
$\mathfrak U,r_\theta\models\theta$, and by soundness again,
$\mathfrak U,r_\theta\models\theta_0$.
\end{proof}

\paragraph{Combining both extensions.}
Finally, consider the full language extending Definition~\ref{def:syntax} with $\all\varphi$
and $\some\varphi$, interpreted in hybrid Kripke models over $\Prop\cup\Nom$ by the clauses of
Definition~\ref{def:semantics} and those above. Let $\Kozhu$ be the Hilbert-style system
obtained by combining all axiom schemes and rules of $\Kozh$ and $\Kozu$ (over the full
language) together with the two bridge axiom schemes
\[
(\mathrm{Incl}_@)\ \ \vdash\ \all\varphi\to\at{i}\varphi,\qquad\qquad
(\mathrm{Back}_\exists)\ \ \vdash\ \some\at{i}\varphi\to\at{i}\varphi.
\]
The axiom $(\mathrm{Incl}_@)$ replaces $\Box$ by $\at{i}$ in $(\mathrm{Incl})$, while $(\mathrm{Back}_\exists)$ replaces $\Diamond$ by $\some$ in $(\mathrm{Back})$.
Soundness of $\Kozhu$ over hybrid Kripke models is immediate: if $[\![\varphi]\!]_V=W$ then
$V(i)\subseteq[\![\varphi]\!]_V$, and if $[\![\some\at{i}\varphi]\!]_V\neq\emptyset$ then
$[\![\at{i}\varphi]\!]_V\neq\emptyset$ and hence $[\![\at{i}\varphi]\!]_V=W$. Note that the
contrapositive of $(\mathrm{Incl}_@)$ for $\sim\varphi$ gives $\at{i}\varphi\to\some\varphi$,
and the contrapositive of $(\mathrm{Back}_\exists)$ for $\sim\varphi$ gives
$\at{i}\varphi\to\all\at{i}\varphi$. Some axioms become redundant in $\Kozhu$: $(\mathrm{Back})$
follows from $(\mathrm{Back}_\exists)$, since $\Diamond\at{i}\varphi\to\some\at{i}\varphi$ is the
contrapositive of $(\mathrm{Incl})$ for $\sim\at{i}\varphi$; and $(\mathrm{Agree})$ follows from
$(\mathrm{Back}_\exists)$ and the instance $\at{j}\at{i}\varphi\to\some\at{i}\varphi$ noted above. We
keep them, so that $\Kozhu$ literally extends $\Kozh$ and $\Kozu$. In the rest of this section $\vdash$ means derivability in
$\Kozhu$. A \emph{global formula} is now a finite conjunction of formulas of the forms
$\at{i}\chi$, $\all\chi$, and $\some\chi$, and $O$ ranges over
$\{\at{j}\mid j\in\Nom\}\cup\{\all,\some\}$.

\begin{lemma}[Global formulas in $\Kozhu$]\label{lem:global-hu}
Let $g$ be a global formula of $\Kozhu$. Then $\vdash g\to\all g$, $\vdash g\to\Box g$, and
$\vdash g\to\at{j}g$ for every $j\in\Nom$. Moreover, (3)--(5) of Lemma~\ref{lem:global-u} hold
for every $O\in\{\at{j}\mid j\in\Nom\}\cup\{\all,\some\}$. Consequently,
Lemmas~\ref{lem:basic}, \ref{lem:subst}, \ref{lem:repl-equiv}, \ref{lem:push},
and~\ref{lem:replace}, Theorem~\ref{thm:sep-mu}, Corollary~\ref{cor:sep-nu}, and
Theorem~\ref{thm:sep-nf} hold for $\Kozhu$, where a formula is \emph{separated} if no bound
variable occurs free inside any subformula $O\psi$.
\end{lemma}
\begin{proof}
For every single-operator global formula $g$, its dual $\sim g$ is again a single-operator
global formula, and $\vdash g\to\all g$: for $g=\all\chi$ by $(4_\forall)$, for $g=\some\chi$ by
$(5_\forall)$, and for $g=\at{i}\chi$ by the contrapositive $\at{i}\chi\to\all\at{i}\chi$ of
$(\mathrm{Back}_\exists)$. Distributing $\all$ over $\land$ gives $\vdash g\to\all g$ for every
global formula $g$, whence $\vdash g\to\Box g$ by $(\mathrm{Incl})$ and $\vdash g\to\at{j}g$ by
$(\mathrm{Incl}_@)$. The rest is as in Lemmas~\ref{lem:global} and~\ref{lem:global-u}, using
$(\mathrm{Nec}_@)$, $(\mathrm{K}_@)$, $(\mathrm{Nec}_\forall)$, and $(\mathrm{K}_\forall)$, and
as in Proposition~\ref{prop:transfer-u}.
\end{proof}

\begin{theorem}[Completeness of $\Kozhu$]\label{thm:combined-completeness}
Every $\Kozhu$-consistent formula is satisfiable in a hybrid Kripke model. Consequently, every
valid formula of the hybrid $\mu$-calculus with the universal modality is derivable in
$\Kozhu$.
\end{theorem}
\begin{proof}
Let $\theta_0$ be $\Kozhu$-consistent, and let $I$ be the finite set of nominals occurring in
$\theta_0$.

\medskip\noindent\textbf{Step 1: normal form and signs.}
Extend the splitting translation $\tau_I$ of Definition~\ref{def:split} to commute with $\all$
and $\some$. Then Lemma~\ref{lem:tau} (with $\all$ and $\some$ included alongside $\at{j}$ in
clause~3(c)) holds with the same proof, so by
Lemma~\ref{lem:global-hu}, $\theta:=\sep{(\tau_I(\theta_0))}$ is separated and $I$-split, and
$\vdash\theta_0\leftrightarrow\theta$. Put
$G:=\{O\psi\in\Sub(\theta)\mid O\in\{\at{i}\mid i\in I\}\cup\{\all,\some\}\}\cup
\{\at{i}j\mid i,j\in I\}$, enumerated so that proper subformulas come first. Define sign
assignments $s\colon G\to\{\top,\bot\}$, the $\LI$-formulas $\alpha^s$, $\widehat g:=O(\psi^s)$,
and $\Gamma_s$ as in Definition~\ref{def:signs}. By the analogue of
Lemmas~\ref{lem:exhaustive} and~\ref{lem:eval}, there is a sign assignment $s$ such that
$\Gamma_s\land\theta^s$ is consistent and $\vdash\Gamma_s\to(\theta\leftrightarrow\theta^s)$.
Lemma~\ref{lem:classes} holds unchanged; it gives the $s$-classes $c$ on $I$, the patterns
$\pi_c$, the formula $C=\neg N\lor\bigvee_c\pi_c$, and the $\LI$-formulas $\Psi_c$ (collecting
$\psi^s$ for $\at{j}\psi\in G$, $j\in c$, $s(\at{j}\psi)=\top$, and $\sim\psi^s$ for
$s(\at{j}\psi)=\bot$).

\medskip\noindent\textbf{Step 2: universal information.} Let
\[
\Phi\ :=\ \bigwedge\{\psi^s\mid \all\psi\in G,\ s(\all\psi)=\top\}\ \land\
\bigwedge\{\sim\psi^s\mid \some\psi\in G,\ s(\some\psi)=\bot\},
\]
and enumerate
$\{\psi^s\mid \some\psi\in G,\ s(\some\psi)=\top\}\cup\{\sim\psi^s\mid \all\psi\in G,\ s(\all\psi)=\bot\}$
as $\chi_1,\dots,\chi_q$. Using $\sim\some\psi^s=\all\sim\psi^s$ and $\sim\all\psi^s=\some\sim\psi^s$, the conjuncts of $\Gamma_s$ not of the form $\at{i}(\cdot)$ are precisely the formulas $\all\chi$ with $\chi$ a conjunct of $\Phi$, and $\some\chi_1,\dots,\some\chi_q$. Hence
$\vdash\Gamma_s\to\all\Phi$, and $\some\chi_l$ is a conjunct of $\Gamma_s$ for every $l$. Since $\vdash\Gamma_s\to\all\Gamma_s$
(Lemma~\ref{lem:global-hu}) and $\vdash\Gamma_s\to C$, we have
$\vdash\Gamma_s\to\all(\Phi\land C)$. As in Claim~1 of
Theorem~\ref{thm:universal-completeness}, $\vdash\all(\Phi\land C)\to\bstar(\Phi\land C)$;
applying $(\mathrm{Nec}_\forall)$ and $(\mathrm{K}_\forall)$ to this and using $(4_\forall)$, we get
\begin{equation}\label{eq:gamma-allstar}
\vdash\Gamma_s\to\bstar(\Phi\land C)\qquad\text{and}\qquad\vdash\Gamma_s\to\all\bstar(\Phi\land C).
\end{equation}

\medskip\noindent\textbf{Step 3: placing the witnesses.} Fix a representative $i_c\in c$ for
each $s$-class $c$. For every $l$, $\vdash\Gamma_s\to\some(\chi_l\land C)$ by $\all C$ and
$\some\chi_l$, and $\some$ distributes over $C=\neg N\lor\bigvee_c\pi_c$. For each class $c$,
$\vdash\pi_c\to i_c$ and $(\mathrm{Intro})$ give $\vdash\chi_l\land\pi_c\to\at{i_c}\chi_l$,
whence $\vdash\some(\chi_l\land\pi_c)\to\some\at{i_c}\chi_l$, and so
$\vdash\some(\chi_l\land\pi_c)\to\at{i_c}\chi_l$ by $(\mathrm{Back}_\exists)$. Hence
\[
\vdash\ \Gamma_s\ \to\ \some(\chi_l\land\neg N)\ \lor\ \bigvee_{c}\at{i_c}\chi_l
\qquad(l=1,\dots,q).
\]
Starting from the consistent formula $\Gamma_s\land\theta^s$, we choose for $l=1,\dots,q$ in
turn one disjunct $\gamma_l$ of this formula such that
$\Gamma_s\land\gamma_1\land\dots\land\gamma_l\land\theta^s$ remains consistent. Let $\Lun$ be the
set of $l$ with $\gamma_l=\some(\chi_l\land\neg N)$, and $\Lnam$ the set of $l$ with
$\gamma_l=\at{i_{c_l}}\chi_l$ for an $s$-class $c_l$. Put
$\Gamma':=\Gamma_s\land\bigwedge_{l=1}^{q}\gamma_l$; it is global, and $\Gamma'\land\theta^s$
is consistent.

\medskip\noindent\textbf{Step 4: the root and the pieces.} Since $\vdash\Gamma'\to C$, as in
Step~3 of Theorem~\ref{thm:hybrid-completeness} either (A) $\Gamma'\land\theta^s\land\neg N$ is
consistent (put $\Gamma:=\Gamma'$), or (B) $\Gamma'\land\theta^s\land\pi_{c_0}$ is consistent
for some $s$-class $c_0$ (put $\Gamma:=\Gamma'\land\at{i_{c_0}}\theta^s$, which is consistent
by $(\mathrm{Intro})$). In both cases $\Gamma$ is global and consistent. For each $s$-class
$c$, define the $I$-split $\LI$-formula
\[
\rho_c\ :=\ \pi_c\ \land\ \Psi_c\ \land\
\bigwedge\{\chi_l\mid l\in\Lnam,\ c_l=c\}
\ \land\ \begin{cases}\theta^s&\text{in case (B), if }c=c_0,\\ \top&\text{otherwise.}\end{cases}
\]
As in Step~3 of Theorem~\ref{thm:hybrid-completeness}, using $(\mathrm{Nom})$ we obtain
$\vdash\Gamma\to\at{i}\rho_{[i]}$ for every $i\in I$. All pieces below are $\Koz$-consistent
$\LI$-formulas, and $\rho_c$, $\theta^s$, $\chi_l$, $\neg N$, $\Phi$, and $C$ are $I$-split.
\begin{itemize}
\item For each $s$-class $c$ (with $i\in c$), $\rho_c\land\bstar(\Phi\land C)$: otherwise
$\vdash\at{i}\rho_c\land\at{i}\bstar(\Phi\land C)\to\at{i}\bot$, contradicting
$\vdash\Gamma\to\at{i}\rho_c$ and $\vdash\Gamma\to\at{i}\bstar(\Phi\land C)$ (by
\eqref{eq:gamma-allstar} and $(\mathrm{Incl}_@)$).
\item In case (A), $\theta^s\land\neg N\land\bstar(\Phi\land C)$: by \eqref{eq:gamma-allstar}
and the consistency of $\Gamma\land\theta^s\land\neg N$.
\item For each $l\in\Lun$, $\chi_l\land\neg N\land\bstar(\Phi\land C)$: otherwise
$\vdash\bstar(\Phi\land C)\to\sim(\chi_l\land\neg N)$, hence
$\vdash\all\bstar(\Phi\land C)\to\all\sim(\chi_l\land\neg N)$, so by \eqref{eq:gamma-allstar}
$\vdash\Gamma\to\sim\some(\chi_l\land\neg N)$, contradicting the conjunct $\gamma_l$ of
$\Gamma$.
\end{itemize}

\medskip\noindent\textbf{Step 5: the model.} By Theorem~\ref{thm:base}, take root-generated
pointed $\LI$-models $(\mathcal{M}_c,r_c)$ of $\rho_c\land\bstar(\Phi\land C)$ for each $s$-class $c$,
$(\mathcal{M}_0,r_0)$ of $\theta^s\land\neg N\land\bstar(\Phi\land C)$ in case (A), and $(\mathcal{M}_l,r_l)$ of
$\chi_l\land\neg N\land\bstar(\Phi\land C)$ for each $l\in\Lun$. Let $\mathfrak{M}$ be their
disjoint union, and form the hybrid Kripke model $\mathfrak{F}$ by redirecting edges into named
worlds exactly as in Step~6 of Theorem~\ref{thm:hybrid-completeness}, with $\all$ and $\some$
interpreted over $W^{\mathfrak F}$. Note that $W^{\mathfrak{F}}$ is non-empty even if
$I=\emptyset$ (in that case, (A) holds and $r_0\in W^{\mathfrak{F}}$), and every root
$r_l$ ($l\in\Lun$) is unnamed and hence belongs to $W^{\mathfrak{F}}$. By the same argument as
in Claim~3 of Theorem~\ref{thm:hybrid-completeness}, together with Lemma~\ref{lem:local}, truth of all $I$-split
$\LI$-formulas is preserved between $\mathfrak{M}$ and $\mathfrak{F}$ at every world of
$W^{\mathfrak{F}}$.

\medskip\noindent\textbf{Step 6: truth in $\mathfrak F$.} Because $\Phi$ is an $I$-split
$\LI$-formula true at every world of $\mathfrak{M}$, it holds at every world of
$\mathfrak{F}$; so the conjuncts $\all\chi$ of $\Gamma_s$ hold everywhere in $\mathfrak F$. For each $l$, $\chi_l$ holds in $\mathfrak{F}$ at
$r_l\in W^{\mathfrak{F}}$ (if $l\in\Lun$) or at $r_{c_l}\in W^{\mathfrak{F}}$ (if $l\in\Lnam$),
so $\some\chi_l$ holds everywhere in $\mathfrak{F}$. Since $\mathfrak{F},r_c\models\rho_c$ for
each $s$-class $c$, the conjuncts $\at{i}(\cdot)$ of $\Gamma_s$ hold everywhere, as in Step~7 of
Theorem~\ref{thm:hybrid-completeness}. So $\Gamma_s$ holds at every world of $\mathfrak{F}$.
Since $\mathfrak{F},w_0\models\theta^s$ (for $w_0:=r_0$ in case (A) and $w_0:=r_{c_0}$ in
case (B)), soundness of $\Kozhu$ and $\vdash\Gamma_s\to(\theta\leftrightarrow\theta^s)$ yield
$\mathfrak{F},w_0\models\theta$, and hence $\mathfrak{F},w_0\models\theta_0$.
\end{proof}
\begin{corollary}[Effective finite model property]\label{cor:small-model}
The hybrid $\mu$-calculus, the modal $\mu$-calculus with the universal modality,
and their combined extension have the effective finite model property: every satisfiable
formula is satisfiable in a finite model of computable size.
\end{corollary}
\begin{proof}
Every satisfiable formula is consistent by soundness.
The splitting and separation translations are effective. In the proofs of
Theorems~\ref{thm:hybrid-completeness}, \ref{thm:universal-completeness},
and~\ref{thm:combined-completeness}, the component models may be chosen finite,
with computable size bounds, by the small model property of the ordinary modal
$\mu$-calculus \cite{Kozen88,ESV18}. The number and defining formulas of these components are
effectively bounded by the input formula. Taking root-generated submodels, disjoint unions,
and edge redirection do not increase the total number of worlds. Thus the resulting models have a computable size bound. For the hybrid $\mu$-calculus, this gives another proof of the finite model property, without the explicit size bound of \cite{Tamura13}.
\end{proof}

\paragraph{Transfer to extensions of $\Koz$.}
The proof of Theorem~\ref{thm:universal-completeness} uses the Kozen--Walukiewicz theorem only
as a black box, so $\Koz$ can be replaced by any Kripke complete extension of it.
A \emph{$\mu$-logic} is a set $\mathsf{L}$ of formulas of the modal $\mu$-calculus which
contains all theorems of $\Koz$ and is closed under $(\mathrm{MP})$, $(\mathrm{Nec})$,
$(\mathrm{Ind})$, and uniform substitution; $\alpha$ is \emph{$\mathsf{L}$-consistent} if
$\sim\alpha\notin\mathsf{L}$. A formula is \emph{valid on} a frame $(W,R)$ if it
is true at every world of $(W,R,V)$ for every valuation $V$, and $(W,R)$ is an
\emph{$\mathsf{L}$-frame} if every formula of $\mathsf{L}$ is valid on it. We say that
$\mathsf{L}$ is \emph{Kripke complete} if every formula valid on all $\mathsf{L}$-frames belongs to
$\mathsf{L}$, and that it has the \emph{finite model property} if every formula valid on all finite
$\mathsf{L}$-frames belongs to $\mathsf{L}$. By Theorem~\ref{thm:base}, $\Koz$ is Kripke complete.
Let $\mathsf{L}_\forall$ be the smallest set of formulas of the language with $\all$ and $\some$
which contains $\mathsf{L}$ and all theorems of $\Kozu$, and which is closed under the rules of
$\Kozu$ and under uniform substitution. For $\mathsf{L}=\Koz$ this is the set of theorems of $\Kozu$,
so the notation is consistent. These notions are used for
$\mathsf{L}_\forall$ in the same way, with $\all$ and $\some$ interpreted over all worlds of the frame.

\begin{theorem}[Transfer]\label{thm:transfer}
Let $\mathsf{L}$ be a Kripke complete $\mu$-logic.
\begin{enumerate}
\item A formula belongs to $\mathsf{L}_\forall$ if and only if it is valid on all
$\mathsf{L}$-frames. In particular, $\mathsf{L}_\forall$ is conservative over $\mathsf{L}$.
\item If $\mathsf{L}$ has the finite model property, then so does $\mathsf{L}_\forall$.
\item If $\mathsf{L}$ is decidable, then so is $\mathsf{L}_\forall$.
\end{enumerate}
\end{theorem}
\begin{proof}
(1) \emph{Soundness.} Fix an $\mathsf{L}$-frame. The set of formulas valid on it contains
$\mathsf{L}$ and all theorems of $\Kozu$, and it is closed under the rules of $\Kozu$. It is
also closed under uniform substitution, since
$[\![\varphi\sigma]\!]_V=[\![\varphi]\!]_{V'}$, where $V'(p):=[\![\sigma(p)]\!]_V$ for
$p\in\mathrm{dom}(\sigma)$ and $V'(p):=V(p)$ otherwise. So it contains $\mathsf{L}_\forall$; hence the $\mathsf{L}_\forall$-frames are precisely the
$\mathsf{L}$-frames. Conservativity follows, since $\mathsf{L}$ is Kripke complete.

\emph{Completeness.} Let $\theta_0$ be $\mathsf{L}_\forall$-consistent.
Proposition~\ref{prop:transfer-u} holds for $\mathsf{L}_\forall$ in place of $\Kozu$, since its proof
uses only the axioms and rules of $\Kozu$ and closure under uniform substitution. So we can repeat
the proof of Theorem~\ref{thm:universal-completeness}, reading $\vdash\varphi$ as
$\varphi\in\mathsf{L}_\forall$ and ``$\Koz$-consistent'' as ``$\mathsf{L}$-consistent''; Claims~2
and~3 now use $\mathsf{L}\subseteq\mathsf{L}_\forall$. We obtain a sign assignment $s$, with the
corresponding formula $\Phi$ and finite set $Q$, such that
\begin{equation}\label{eq:pieces}
\theta^s\land\bstar\Phi\qquad\text{and}\qquad \chi\land\bstar\Phi\quad(\chi\in Q)
\end{equation}
are $\mathsf{L}$-consistent. Since $\mathsf{L}$ is Kripke complete, each formula in
\eqref{eq:pieces} is true at some world of a model based on an $\mathsf{L}$-frame. Validity of
formulas of the modal $\mu$-calculus is preserved under generated subframes and disjoint unions.
So we may take each model to be generated by the chosen world, and the disjoint union
$\mathfrak U$ of these models is again based on an $\mathsf{L}$-frame. As before, $\Gamma_s$
holds at every world of $\mathfrak U$ and $\mathfrak U,r_\theta\models\theta^s$, so
$\mathfrak U,r_\theta\models\theta_0$ by soundness.

(2) If $\mathsf{L}$ has the finite model property, the models of the formulas in
\eqref{eq:pieces} can be chosen on finite $\mathsf{L}$-frames. Passing to generated subframes
and taking the finite disjoint union $\mathfrak U$ yields a model of $\theta_0$ based on a
finite $\mathsf{L}$-frame, which is a finite $\mathsf{L}_\forall$-frame by~(1).

(3) By the proof of (1), $\theta_0$ is $\mathsf{L}_\forall$-consistent if and only if there is a
sign assignment $s$ such that all formulas in \eqref{eq:pieces} are $\mathsf{L}$-consistent: the
direction from left to right is the first part of the completeness proof, and for the converse we
construct $\mathfrak U$ and use soundness. The separated form of $\theta_0$ is computable, and
there are only finitely many sign assignments. So a decision procedure for $\mathsf{L}$ yields
one for $\mathsf{L}_\forall$.
\end{proof}

In the multi-modal setting, the transfer theorem extends to a finite set $\mathsf{Act}$ of
actions. With $(\mathrm{Incl})$ for each action, the proof uses
$\bstar\Phi:=\nu x.(\Phi\land\bigwedge_{a\in\mathsf{Act}}\Box_a x)$, with $x$ fresh.
This formula requires $\Phi$ at every world reachable by finitely many steps using any of
these actions. The generated subframes are taken with respect to all action relations:
setting even a relation for an action absent from the input formula to the empty relation
may take the resulting frame outside the class of $\mathsf{L}$-frames.

Baltag, Bezhanishvili, and Fern\'andez-Duque \cite[Theorems~III.5 and~VII.2; Corollary~VII.3]{BBF21} proved Kripke completeness and the
finite model property for a large family of $\mu$-logics, including the least $\mu$-logics
containing $\mathsf{wK4}$ (weakly transitive frames), $\mathsf{K4}$, and $\mathsf{S4}$. With Theorem~\ref{thm:transfer}, this gives complete
axiomatisations of the $\mu$-calculus with the universal modality over the corresponding classes of frames, with the finite model property and decidability.

\begin{remark}[Fixpoints make the transfer work]\label{rem:transfer-fix}
The analogue of Theorem~\ref{thm:transfer} for basic modal logic is false: adding the universal
modality may destroy the finite model property \cite{Wolter94}, decidability \cite{Spaan93}, and
even Kripke completeness \cite[Corollary~9.6.5]{Kracht99}. The reason is that $\Phi$ must hold at
\emph{every} world of a piece. In basic modal logic this is expressed only by the infinite set
$\{\Box^n\Phi\mid n\ge0\}$, so properties of $\mathsf{L}$ itself do not suffice; one needs the
corresponding properties of its global consequence relation \cite{GP92}. In the $\mu$-calculus
the single formula $\bstar\Phi$ is enough. The price is that global subformulas may now occur
under fixpoint binders, and this is where the separation theorem is needed.
\end{remark}
\section{Concluding remarks and open problems}\label{sec:conclusion}
We have shown that Kozen's axiomatisation is complete for the hybrid $\mu$-calculus ($\Kozh$),
for the modal $\mu$-calculus with the universal modality ($\Kozu$), and for their combination
($\Kozhu$). All three proofs are reductions to the Kozen--Walukiewicz theorem based on a
single idea: a subformula whose denotation does not depend on the current world switches at
most once in a fixpoint iteration, and this is provable inside the Hilbert system
(Theorem~\ref{thm:sep-mu}). Once such global subformulas are separated from fixpoint binders,
their Boolean values can be guessed deductively, reducing consistency to ordinary
$\mu$-calculus formulas. For the universal modality, the Kozen--Walukiewicz theorem can be replaced
by the completeness of any Kripke complete extension of $\Koz$ (Theorem~\ref{thm:transfer}).

For nominals, the method relies on two facts: satisfaction formulas are global, and edges into named worlds
can be redirected. With a converse modality, redirection changes the predecessors of $r_c$, and
the base case would need a Kozen-style completeness theorem for the two-way $\mu$-calculus,
which is open \cite{AELMV23}. With the binder $\downarrow$, a bound $\at{i}$ is no longer global.
For pure extensions \cite{BtC06}, redirection does not preserve frame properties.

We close with a question that lies just beyond the present method. Separation still goes
through essentially as it stands; what is missing is the model construction.

\paragraph{Global counting.} Let $\some_{\ge k}\varphi$ be true at every world if at least $k$ worlds of the model satisfy $\varphi$, and at no world otherwise; so $\some_{\ge 1}$ is the
operator $\some$ of Section~\ref{sec:universal}. These operators are global and monotone, so
Section~\ref{sec:separation} applies once the laws of Lemma~\ref{lem:global-u} are available.
They also capture the uniqueness condition of nominals: the formula
$\some_{\ge 1}\alpha\land\sim\some_{\ge 2}\alpha$ says that $\alpha$ holds at exactly one world,
so \emph{any} formula can play the role of a nominal. The difficulty is the model construction.
After a sign assignment, upper bounds $\sim\some_{\ge k}\chi$ must hold in the glued model, but
the Kozen--Walukiewicz theorem gives no control over the number of $\chi$-worlds in a piece,
and taking disjoint unions multiplies them. For nominals, Section~\ref{sec:completeness} solves
the case ``at most one'' by redirecting edges. This works because nominals are letters, whose
truth values are not affected by redirection. Here $\chi$ is an arbitrary $\mu$-formula, its
truth value may change when edges are redirected, and Lemma~\ref{lem:local} no longer applies.
\emph{Is Kozen's axiomatisation, extended by a natural axiomatisation of global counting,
complete?} Already the case in which all upper bounds are of the form ``at most one'' would be
of interest.

\section*{Declaration of generative AI and AI-assisted technologies in the manuscript preparation process}
The author used the generative AI tools Claude (Anthropic) and Gemini (Google) substantially in
this work. The proof strategies for the main results, Theorem~\ref{thm:hybrid-completeness}
(Completeness of $\Kozh$) and Theorem~\ref{thm:transfer} (Transfer), emerged from extensive
interactive discussions between the author and these tools, with substantial contributions from
the tools.
The tools were also used in preparing the \LaTeX{} manuscript, including revising the English text,
searching and checking the literature, and generating the scripts used to draw the figures. The
author verified every proof in the paper himself, reviewed and edited all content produced with
these tools, and takes full responsibility for the mathematical correctness and the content of the
manuscript.


\end{document}